\documentclass[a4paper,11pt,onecolumn]{article}
\usepackage[width=161mm,top=25mm,bottom=24mm,headheight=24pt,headsep=6mm]{geometry}
\usepackage[T1]{fontenc}
\usepackage{lmodern}
\usepackage{microtype}
\usepackage{amsmath,amssymb,amsthm,graphicx,booktabs,xcolor,xurl}
\usepackage{cite}
\usepackage{fancyhdr,titlesec,caption,enumitem,placeins}
\usepackage[unicode=true,bookmarksnumbered=true,pdfdisplaydoctitle=true]{hyperref}
\usepackage{bookmark}
\definecolor{ink}{HTML}{172C3D}
\definecolor{accent}{HTML}{115C64}
\definecolor{muted}{HTML}{465E6C}
\hypersetup{pdfauthor={Teng Lu, Xuan He, Qifa Yan, Xiaohu Tang},pdftitle={Chunk Granularity and Load Tradeoffs for AllReduce on Even Square Tori},colorlinks=true,linkcolor=accent,citecolor=accent,urlcolor=accent}
\graphicspath{{figures/}}
\renewcommand{\headrulewidth}{0.35pt}
\renewcommand{\headrule}{\hbox to\headwidth{\color{accent!38}\leaders\hrule height\headrulewidth\hfill}}
\fancypagestyle{opening}{\fancyhf{}\renewcommand{\headrulewidth}{0pt}\fancyfoot[C]{\sffamily\small\color{muted}\thepage}}
\renewcommand{\thesection}{\Roman{section}}
\renewcommand{\thesubsection}{\thesection-\Alph{subsection}}
\titleformat{\section}{\large\sffamily\bfseries\color{ink}\raggedright}{\textcolor{accent}{\thesection.}}{0.7em}{}
\titleformat{\subsection}{\sffamily\bfseries\color{accent}\raggedright}{\Alph{subsection}.}{0.65em}{}
\titlespacing*{\section}{0pt}{3.1ex plus 0.5ex minus 0.5ex}{1.3ex}
\titlespacing*{\subsection}{0pt}{2.4ex plus 0.4ex minus 0.4ex}{0.9ex}
\setlist{leftmargin=1.8em,topsep=0.4em,itemsep=0.28em,parsep=0pt}
\setlist[itemize]{label=\textcolor{accent}{\small$\bullet$}}

\allowdisplaybreaks[1]
\newcommand{\stephead}[1]{\par\smallskip\noindent{\sffamily\bfseries\color{ink}#1.}\enspace\ignorespaces}
\newcommand{\Le}{\ell_{\mathrm{eq}}^{(=)}}
\newcommand{\La}{\ell_{\mathrm{eq}}^{(\le)}}
\newcommand{\Lv}{\ell_{\mathrm{var}}^{(\le)}}
\DeclareMathOperator{\dist}{dist}
\newtheoremstyle{reading}{8pt plus 2pt}{7pt plus 2pt}{\normalfont}{}{\sffamily\bfseries\color{accent}}{.}{0.5em}{\thmname{#1}\thmnumber{ #2}\thmnote{ (#3)}}
\theoremstyle{reading}
\newtheorem{theorem}{Theorem}
\newtheorem{proposition}{Proposition}
\newtheorem{corollary}{Corollary}
\newtheorem{lemma}{Lemma}
\newtheorem{example}{Example}

\newcommand{\BIBdecl}{\small\setlength{\itemsep}{0.32em}\setlength{\parsep}{0pt}\setlength{\emergencystretch}{3em}}
\begin{document}
\raggedbottom
\thispagestyle{opening}
\begin{center}

{\sffamily\bfseries\color{ink}\fontsize{20pt}{25pt}\selectfont Chunk Granularity and Load Tradeoffs\\for AllReduce on Even Square Tori\par}
\vspace{7pt}
{\large Teng Lu\textsuperscript{1}, Xuan He\textsuperscript{2}, Qifa Yan\textsuperscript{2}, and Xiaohu Tang\textsuperscript{2}\par}
\vspace{5pt}
{\footnotesize\color{muted}
\textsuperscript{1}School of Computer Science and Engineering, Guangdong Key Laboratory of Information Security Technology,\\
Sun Yat-sen University, Guangzhou 510006, China\\[2pt]
\textsuperscript{2}Information Coding and Transmission Key Laboratory of Sichuan Province,\\
Southwest Jiaotong University, Chengdu 611756, China\par}
\end{center}
{\color{accent}\hrule height 0.75pt}
\vspace{10pt}
{\small\noindent{\sffamily\bfseries\color{accent}Abstract}\enspace
We investigate how finely to partition an AllReduce input to balance
link loads on an $m\times m$ torus with even $m\ge4$. Each vertex contributes
$M$ bytes, with $M$ scalable to realize rational chunk shares.
We require minimum communication volume $2(m^2-1)M$ byte-hops
and at most $2m-1$ rounds, and minimize the sum of the peak directed
link loads over the rounds. Every feasible uncoded schedule admits a
timed dual-root forest representation. Mirroring one half preserves
the optimum, whereas forcing earliest arrival can increase the load.
The minimum chunk count for perfect balance is $2m^2$, even with variable sizes. For $1\le t\le m$, a staged schedule on uniform
column strips uses $2mt$ equal chunks and incurs at most $1+1/t$
times the averaging bound. It improves on earliest arrival along
the same routes for $t<m$ and attains the unrestricted optimum at
$t=m-2,m-1$ for the prescribed equal counts. For every fixed relative
tolerance $\varepsilon>0$, the minimum budget is $\Theta_\varepsilon(m)$
for both equal and variable sizes. We combine schedules in parallel,
discard surplus templates and use torus automorphisms to separate
their root edges. Together with finite-size lower bounds, these
constructions and schedule replay certify optimality in $810$ of $1{,}392$ instances,
including six obtained by separating root edges. On the $8\times8$
torus, a $10\%$ tolerance reduces the minimum equal-chunk budget
from $128$ to $32$.
\par\medskip\noindent{\sffamily\bfseries\color{accent}Index Terms}\enspace AllReduce, collective communication, torus interconnects, chunk
granularity, scheduling, discrepancy.\par}
\vspace{9pt}{\color{accent!35}\hrule height 0.45pt}
\section{Introduction}\label{sec:intro}
AllReduce lies on the critical path of distributed training and many
large-scale scientific computations. Data-parallel workers sum gradients
before updating a model, tensor-parallel layers combine partial
activations across accelerators, and iterative solvers use global inner
products to compute search directions. AllReduce combines all input vectors
elementwise and returns the complete result to every node. We assume
an exact, associative, commutative reduction. Its communication cost
depends on the interconnect. Multiport meshes and tori connect neighbors
directly, avoiding the cost of scaling a separate high-radix switching
core. IBM Blue Gene/L and Blue Gene/Q use three- and five-dimensional
tori,
respectively~\cite{adiga2005bluegenel,chen2011bluegeneq,kumar2014bluegeneqcollectives},
and Fugaku uses the six-dimensional TofuD
mesh/torus~\cite{ajima2018tofud,sato2022fugaku}. Google TPU v4 and v5p
connect accelerators in three-dimensional
tori~\cite{jouppi2023tpuv4,vahdat2023tpuv5p}, while the Cerebras wafer
uses a two-dimensional mesh~\cite{lie2023cerebras}. Each node in a direct
network acts as a source, a destination, and a relay. To use the
available bandwidth, a collective must keep links busy in both directions
along multiple dimensions.

In a synchronous round, each dependency advances by at most one
physical hop. The busiest directed link sets the transfer time. Sending the entire vector along one
spanning tree leaves many ports idle. To spread the load, schedulers
partition each node's $M$-byte vector into $K$ \emph{logical chunks} and
route them concurrently on trees related by symmetry~\cite{sp}. Each
chunk can be routed and timed independently. Splitting a transfer into
packets on a fixed route at a fixed time adds no such freedom. For a finite layer gradient or tensor slice, however, the
equal-chunk payload $M/K$ can fall below the efficient
transfer size for direct memory access (DMA) or the size of a vector
tile. Launch and framing overheads can then consume a larger share of the
transfer time, and a static schedule must track more buffer slices and
synchronization events. We study this tradeoff on the ideal multiport
square torus $G_m=C_m\square C_m$ with even side length $m\ge4$ and
$p=m^2$ nodes. We fix the minimum volume $Q_0=2(p-1)M$ byte-hops and the
adjacent-root deadline $R_0=2m-1$ physical rounds. Averaging over the
$4p$ directed links bounds the sum of the round peaks from below by
$Q_0/(4p)$ bytes. We seek the \emph{fewest logical chunks} that keep this
sum within a factor $1+\varepsilon$ of the bound for a given
$\varepsilon\ge0$.

Topology-aware collectives address the latency and bandwidth costs of a
given message. Classical
reductions adapt the communication pattern to the vector
length~\cite{rabenseifner2004reduction,thakur2005mpich,chan2007collective}.
Ring AllReduce attains bandwidth optimality on tree
networks~\cite{patarasuk2009ring}, and multiport algorithms exploit
several links at once~\cite{chan2006multiport}. On tori, bucket
algorithms handle large vectors~\cite{jain2010bucket}, nonminimal routes
exploit idle links~\cite{sack2012nonminimal,sack2015multiported}, and
Blue Gene/Q uses edge-disjoint spanning trees~\cite{kumar2013bluegene}.
Bine improves locality~\cite{desensi2025bine}, while Swing and Trivance
exploit shortcuts between peers~\cite{desensi2024swing,trivance}. A
routed peer exchange can traverse several physical hops in one logical
step. For one-hop rounds, the closest comparison is the even-side
construction of Cherniavskii et al.~\cite[Thm.~4.2 and Prop.~A.6]{sp}.
On $G_m$, their main SP-Allreduce algorithm uses one root per chunk
and takes $2m$ rounds~\cite[Thm.~4.1]{sp}. Their separate construction
in Proposition~A.6 uses adjacent roots. Every vertex is within $m-1$
hops of a root, so reduction and broadcast each take $m-1$ rounds.
One exchange between the roots gives $2m-1$ rounds at volume $Q_0$.
Applying the $4m^2$ group elements of~\cite[Sec.~3]{sp} to this schedule
and assigning one equal chunk per group element balances every directed
link in every round. This gives a sufficient budget of $4m^2$ chunks,
or $256$ on an $8\times8$ torus. We determine
the minimum budget for perfect balance and its growth rate
under any fixed positive load tolerance.

Collective synthesis and tree packing bring the choice of chunks or trees
into the optimization. SCCL explores latency--bandwidth tradeoffs for
equal chunks via reduce-scatter and all-gather~\cite{sccl}. OptCCL
jointly optimizes reduction and dissemination for AllReduce~\cite{optccl}. The search can exploit communication
sketches in TACCL~\cite{shah2023taccl}, multicommodity flows in
TE-CCL~\cite{liu2024teccl}, and symmetries of topology and demand in
SyCCL~\cite{syccl}. For a given chunk size, HeteCCL models each
link by the number of chunks it can carry in parallel during a
reference step~\cite{hete}. Blink seeks a small set of trees~\cite{blink}, and
ForestColl optimizes throughput under tree packing constraints, including
a prescribed number of trees rooted at each compute node~\cite{forest}. MSCCLang and MSCCL++ provide
programmable abstractions for compiling and executing GPU
collectives~\cite{cowan2023mscclang,hwang2026mscclpp}, and wafer-scale
Reduce exploits the underlying mesh~\cite{luczynski2024wafer}. For the
sum of round peaks, the key distinction is \emph{when} each link carries
traffic. Time-expanded schedules record this information, whereas
cumulative edge loads in static flows and tree packings discard it. Two
links with identical totals can peak in different rounds, so the sum of
round peaks can exceed the largest cumulative load. A tree count alone does not determine this sum. Even with fixed routes, unequal chunk weights and
waiting at intermediate nodes can change the peaks. Under $Q=Q_0$ and
$R\le R_0$, we seek the minimum budget at each tolerance and, conversely,
the least load within each budget for uncoded schedules with equal or
variable chunk sizes.

To relate the two quantities, we first identify which transmissions the
volume and round constraints force. For each chunk, a node's \emph{shadow
set} records the sources that could have reached it, regardless of which
operands it caches. One transmission can reduce the minimum number of
shadows covering all sources by at most one. At minimum volume, this bound and
the deadline force the same structure on every chunk. Two trees gather partial results at adjacent roots in the first
$m-1$ rounds. The roots exchange these results in both directions in
round $m$ and broadcast the full result in the last $m-1$ rounds.
Reversing time and link directions lets us mirror the less costly half of
the schedule without losing optimality. Within a half, delaying some
transmissions to nearby nodes can relieve the peaks caused by serving an
entire distance layer at its earliest arrival time. The exchange,
however, is fixed in round $m$ for every chunk. Only root edges carry
traffic then, so perfect balance requires a chunk on each of the $2m^2$
undirected edges, regardless of chunk weights. We attain this minimum
with a shortest-path forest invariant under the half-turn swapping its
roots. Its $4m^2$ symmetry images coincide in pairs, allowing one chunk
per pair. With fewer chunks, causal cones limit how many nodes the first
few outward steps can reach, and the total variation distance from equal
shares bounds how much reweighting can reduce the peaks.

For a fixed positive tolerance, only a vanishing fraction of the root
edges is needed as $m$ grows. Independent sampling gives a sufficient
budget of $O_\varepsilon(m\log m)$ through a union bound over links
and rounds. To remove the logarithmic factor, we keep all row shifts
at $t$ evenly spaced column offsets and add the coordinate transposes.
The timing of the vertical branches now matters. Starting each branch
as soon as its column is reached makes the two orientations compete
for the same links. Waiting until the entire root row is ready assigns
the two orientations to different axes at every step. The longest
path still takes $m-1$ steps, and counting the offsets in a half-ring
gives the last step's peak exactly. This lets us quantify the gain
from waiting while holding every route fixed.

At finite counts we reuse schedules across different partitions.
For example, a $32$-chunk schedule and a $48$-chunk schedule on
$G_8$ can run concurrently on $80$ chunks. Which links carry their
exchanges determines whether their peak loads add. A reflection of
one schedule separates the two sets of root edges and attains the
integer lower bound at this count.

We obtain four main results.
\begin{itemize}
\item Every feasible schedule admits a timed dual-root forest
representation that preserves each link load in each round. Mirroring
preserves the optimum. On $G_4$ with $13$ equal chunks, allowing nodes to
wait lowers the minimum normalized load from $11/13$ under earliest
arrival to $7/13$. Here the normalized load is the sum of the round peaks
in bytes divided by $M$.
\item The minimum budget for perfect balance is $2m^2$ for both equal and
variable sizes, half the count of the symmetrized dual-root
construction in~\cite[Prop.~A.6]{sp}. With exactly $k$ equal
chunks, balance is attainable precisely when $2p\mid k$. The minimum
normalized load is $(p-1)/k$ for $k=2p-c$, $0\le c\le4$, and $(2m-1)/k$
for $1\le k\le2m$. The latter optimum also holds when we allow at most
$k$ chunks with arbitrary positive rational shares.
\item Causal cones, idle ports near the exchange and total variation
give finite-budget lower bounds. For $1\le t\le m$, staged transmission
on uniform column strips attains normalized load
$[(m-1)(t+1)+(t\bmod 2)]/(2mt)$ with $2mt$ equal chunks. This is at most
$(1+1/t)B$, where $B=(p-1)/(2p)$. Relative to earliest arrival on
the same routes, the reduction in load is
$[m-\gcd(m,t)-(t\bmod 2)]/(2mt)$. At $t=m-2$ and $t=m-1$ the staged
schedule attains the unrestricted optimum for the prescribed equal
count. Since the largest chunk is active in every round, both minimum
budgets grow as $\Theta_\varepsilon(m)$ for fixed $\varepsilon>0$.
\item We give a recurrence for combining schedules and deleting
surplus templates. Relabeling vertices to make the root edges
disjoint saves a peak unit when two schedules each have unit exchange
peak. This yields six exact optima, including $\Le(8,80)=41/80$.
Overall, the bounds match in $810$ of $1{,}392$ instances on
$G_4$, $G_6$ and $G_8$. On $G_4$, increasing the prescribed count
from $13$ to $14$ raises the optimum from $7/13$ to $9/14$, even
though a budget of $14$ permits the $13$-chunk schedule. On $G_8$,
allowing $10\%$ excess load reduces the minimum equal-chunk budget
from $128$ to $32$.
\end{itemize}

The remainder of this paper is organized as follows.
Section~\ref{sec:model} defines the load curves and their inverse
budget thresholds. Section~\ref{sec:normal} reduces the search to
timed forests and identifies the scheduling choices that affect
the peaks. Section~\ref{sec:balance} determines the exact optima
at both ends of the budget range. Section~\ref{sec:causal}
bounds the intermediate range and derives the exact loads of
two timing rules on the same column strips. Section~\ref{sec:eval}
combines schedules to certify finite optima and relates chunk
size to implementation cost. Section~\ref{sec:scope} examines
which conclusions extend to other tori, and
Section~\ref{sec:conclusion} summarizes the main results.

\section{System Model and Problem Formulation}\label{sec:model}
Finer partitions give the scheduler more ways to spread traffic,
but each independently timed chunk also requires its own routing
and dependency decisions. We model uncoded forwarding over a
multiport torus, allowing one physical hop per round. In this
model the forward problem minimizes the sum of the round peaks
under a given chunk budget. Its inverse asks for the smallest
budget that meets a given load tolerance.

For even $m\ge4$, the square torus $G_m=C_m\square C_m$ has
vertex set $V=\mathbb Z_m^2$ of size $p=m^2$. Each directed
arc changes one coordinate by $+1$ or $-1$ modulo $m$, giving
$2p$ undirected edges and $4p$ directed arcs. Since the cyclic
distances in the two coordinates add, the diameter is $H=m$.
Each arc carries $b$ bytes per second, and the multiport model
allows opposite directions and distinct ports to operate
concurrently without a shared injection or reception limit.

Each vertex contributes an $M$-byte vector and requires the
same coordinatewise reduction of all $p$ vectors under an exact
associative and commutative binary operation. To schedule parts
of the vector independently, all vertices use a common partition
of the coordinates into $k$ indivisible logical chunks. Chunk
$j$ has size $w_j>0$, with $\sum_{j=1}^k w_j=M$ and
$w_j/M\in\mathbb Q$, so equal chunks have size $M/k$.
Clearing a common denominator realizes the shares in whole
bytes at a suitable scale, whereas a prescribed integer $M$
requires each $w_j$ to be integral for byte alignment.

An operand for chunk $j$ carries one partial value per coordinate
of that chunk and therefore occupies $w_j$ bytes. We track
which inputs it represents through its \emph{support}, the set
of sources contributing to the partial reduction. Initially,
vertex $v$ holds its own input with support $\{v\}$. It may
retain and copy operands, and it may combine two operands of
the same chunk whenever their supports are disjoint. The union
of those supports gives the support of the result. Because the
reduction acts on each coordinate independently, no operation
codes across coordinates or chunks. Completion requires every
vertex to hold an operand with support $V$ for each chunk.

The schedule is independent of the input values. At the start
of a synchronous round, each vertex may send any available
operands to immediate neighbors, including several operands
of the same chunk. A received operand becomes available only
at the end of the round, so each dependency advances by at most
one physical hop. Let $V_{a,t}$ be the sum of the operand sizes
sent on directed arc $a$ in round $t$. Coalescing operands into
one message leaves every contribution to this sum intact.
Numbering the nonempty rounds consecutively from $1$ to $R$,
we constrain the total volume and the number of rounds by
\begin{equation}
\begin{aligned}
 Q&=\sum_{t=1}^R\sum_a V_{a,t}=Q_0=2(p-1)M,\\
 R&\le R_0=2m-1=2h+1,\qquad h=m-1 .
\end{aligned}
\label{eq:budget}
\end{equation}
Here $Q$ counts byte-hops. Theorem~\ref{th:normal} will show
that $Q_0$ is the minimum volume and that any schedule attaining
it under this deadline uses all $R_0$ rounds.

Since a round ends only after its busiest arc completes its
transfers, summing the peak transfer times gives the bandwidth
cost $L$. Replacing each peak by the corresponding average
gives the lower bound $B_0$,
\begin{equation}
 L=\frac{1}{b}\sum_{t=1}^R\max_a V_{a,t},\qquad
 B_0=\frac{Q_0}{4pb}=\frac{p-1}{2p}\frac{M}{b}.
\label{eq:object}
\end{equation}
The gap between the peak and the mean over the $4p$ arcs is
nonnegative in every round. Consequently, $L\ge B_0$, with
equality precisely when all arcs carry the same load within
each round. We call this condition \emph{perfect balance}.
The busiest arc may change with $t$, so the maximum cumulative
load $\max_a\sum_t V_{a,t}$ can be strictly smaller than
$\sum_t\max_a V_{a,t}$. To track the cost of redistributing
traffic across rounds, we also count messages after coalescing
all transfers on each arc in each round. With startup time
$\alpha$ per round, the modeled time and message count are
\[
 T_{\mathrm{model}}=\alpha R+L,\qquad
 S=\sum_{a,t}\mathbf{1}\{V_{a,t}>0\}.
\]
We measure load in units of $M/b$ throughout the analysis, writing
\[
 \ell=\frac{bL}{M},\qquad B=\frac{bB_0}{M}=\frac{p-1}{2p},
 \qquad \frac{\ell}{B}=\frac{L}{B_0}.
\]

\begin{table}[!htbp]
\caption{Network parameters, load, and chunk budgets}
\label{tab:notation}
\centering
\small
\setlength{\tabcolsep}{3pt}
\renewcommand{\arraystretch}{1.13}
\begin{tabular}{@{}l@{\hspace{0.9em}}p{0.77\columnwidth}@{}}
\toprule
Symbol & Meaning\\
\midrule
$m,p,H,h$ & Even side length, $p=m^2$ vertices, diameter $H=m$, and $h=m-1$ rounds on each side of the exchange.\\
$M,b$ & Input bytes per vertex and bytes per second per directed arc.\\
$k,K,w_j$ & Actual chunk count, prescribed count or budget, and size of chunk $j$ in bytes.\\
$R_0,Q_0$ & Deadline $2m-1$ and minimum volume $2(p-1)M$ in byte-hops.\\
\midrule
$V_{a,t}$ & Payload on arc $a$ in round $t$, in bytes.\\
$L,B_0$ & Sum of peak transfer times and its averaging bound, in seconds.\\
$\ell,B$ & Normalized load $bL/M$ and benchmark $bB_0/M$.\\
$T_{\mathrm{model}},S$ & Modeled time $\alpha R+L$ and number of occupied arc--round pairs.\\
$t,T_t,\delta_t$ & Number of selected column offsets, their set, and the parity term $\delta_t=t\bmod 2$ in the strip construction.\\
$\ell_{\mathrm{st}},\ell_{\mathrm{ea}}$ & Normalized loads for staged and earliest arrival times on the same strip routes.\\
$U(A),C_m(k)$ & Peak sum in chunk units for schedule $A$, and the least sum of component bounds covering at least $k$ chunks.\\
\midrule
$\Le(m,K)$ & Minimum $\ell$ for exactly $K$ equal chunks.\\
$\La(m,K)$ & Minimum $\ell$ for at most $K$ equal chunks.\\
$\Lv(m,K)$ & Minimum $\ell$ for at most $K$ chunks with positive rational shares.\\
$K_{\mathrm{eq}}^*,K^*$ & Least budgets meeting $\ell\le(1+\varepsilon)B$ for equal and variable sizes, respectively.\\
\bottomrule
\end{tabular}
\end{table}

Three scheduling choices give rise to three load curves.
A prescribed count fixes an equal partition, whereas a budget
allows the scheduler to use fewer equal chunks if that reduces
the load. A scheduler that can also vary the chunk sizes has
the additional freedom to shift weight between routes.

For an integer $K\ge1$, let $\Le(m,K)$ denote the minimum of
$\ell$ under~\eqref{eq:budget} with \emph{exactly} $K$ equal
chunks. If $K$ instead caps the number of equal chunks, the
scheduler chooses the actual count $k$ to minimize the load.
This gives the lower envelope
\[
 \La(m,K)=\min_{1\le k\le K}\Le(m,k).
\]
When the scheduler can choose both the count and the sizes,
define $\Lv(m,K)$ as the infimum of $\ell$ under~\eqref{eq:budget}
over all $1\le k\le K$ and all positive rational shares $w_j/M$
summing to one. Section~\ref{subsec:normal} proves attainment.
Multiplying any of these minima by $M/b$ gives the corresponding
bandwidth cost in the rational-share model. For a prescribed whole-byte
input, this value is attainable if an optimal partition has integer
chunk sizes at that $M$ (Appendix~\ref{app:formulation}).

Increasing a budget preserves every previously feasible schedule,
so both envelopes are nonincreasing in $K$. Since the variable-size
class includes equal partitions, $\Lv(m,K)\le\La(m,K)$. The same
nesting argument fails for prescribed counts. Splitting one chunk
generally destroys equality of sizes, and repartitioning the
entire vector can increase the peak number of chunks on a link.
Thus the prescribed-count curve can rise even as its budget
envelope falls or stays flat.

Reading each budget envelope at a fixed load target gives the
inverse problem. For a relative tolerance $\varepsilon\ge0$,
the first budget at which each envelope meets the target is
\[
\begin{aligned}
 K_{\mathrm{eq}}^*(m,\varepsilon)
 &=\min\{K\ge1:\La(m,K)\le(1+\varepsilon)B\},\\
 K^*(m,\varepsilon)
 &=\min\{K\ge1:\Lv(m,K)\le(1+\varepsilon)B\}.
\end{aligned}
\]
Table~\ref{tab:notation} summarizes the notation. We will trace
the two envelopes from $K=1$ to $K=2m^2$, where both first
reach the averaging bound. Even at the first point on this
curve, the round limit constrains the choice of routes.

\begin{example}[The geometry of $G_4$]\label{ex:g4}
The $4\times4$ torus has $p=16$ vertices, $4p=64$ directed arcs,
and diameter $H=4$. A single root must collect the contribution
of its antipode, four hops away, before returning the completed
reduction to that antipode. Reduction followed by broadcast
through that root therefore takes at least $4+4=8$ rounds.

With adjacent roots $(0,0)$ and $(1,0)$, every vertex lies at
most one horizontal hop from a root column and at most two
vertical hops from row zero. Since vertex $(2,2)$ attains both
maxima, the pair has covering radius $h=3$. Assigning each
vertex to its nearer root and following shortest paths gives
two trees of maximum depth three. Together they use $16-2=14$
transmissions to reduce each chunk in rounds $1$--$3$. After
the roots exchange partial reductions in round $4$, the trees
carry the complete result back to all vertices in rounds
$5$--$7$. The resulting schedule has
\[
 R_0=7,\quad Q_0=(14+2+14)M=30M,
 \quad B=\frac{15}{32}.
\]
\end{example}

The two trees in Example~\ref{ex:g4} meet both the volume
and the round constraints. A general schedule, however, may
cache and copy several partial reductions of the same chunk
and interleave their transmissions. To bound the load for
every admissible schedule, we must first establish whether
such freedom can bypass the two-root structure.

\section{Timed Dual-Root Forests and Clock Separation}\label{sec:normal}
Representing each cached operand by its contributing sources
would require distinguishing exponentially many subsets even
for one chunk. We can resolve the structural question in
Section~\ref{sec:model} by tracking a single count, the fewest
vertices whose combined source sets could cover all inputs.
At the minimum volume $Q_0$, equality in this count and the
deadline of $2m-1$ rounds in~\eqref{eq:budget} force a timed
dual-root forest representation that preserves every round
peak. We use this representation to identify which scheduling
choices can change the attainable load at a fixed budget.

\subsection{A Normal Form at Minimum Volume}\label{subsec:normal}
A \emph{timed dual-root forest} consists of two vertex-disjoint
rooted trees that together span $V$. Each tree edge specifies
a physical arc and a transmission round. In a broadcast forest,
each nonroot receives once from its parent, with transmission
times increasing strictly along every path away from a root.
In a reduction forest, each nonroot sends once to its parent,
strictly after receiving from all its children. In either
direction, a vertex may wait before forwarding.

\begin{theorem}[Timed dual-root normal form]\label{th:normal}
Every exact AllReduce in the model of Section~\ref{sec:model} has
$Q\ge Q_0$. Under~\eqref{eq:budget}, $R=2m-1$ and each positive
chunk admits the following realization on its original arcs and
rounds. A reduction forest gathers the two partial results at
adjacent roots in rounds $1,\ldots,h$. The roots exchange these
results in both directions in round $m$. A broadcast forest with
the same roots distributes the result in rounds $m+1,\ldots,2m-1$.
Each forest uses $p-2$ transmissions. The realization preserves
every $V_{a,t}$, although the values carried by individual operands
may change. Conversely, any such choice of forests and root edge
for each chunk gives a feasible schedule.
\end{theorem}

\begin{proof}
We count transmissions without assuming a tree structure,
then use the equality conditions to recover the trees and the
exchange. To complete the proof, we assign legal operands to
the recovered transmissions.

\smallskip
\noindent{\sffamily\bfseries\color{ink}1) Lower bound via shadow covers.}
We adapt the cover argument and equality conditions
of~\cite[Prop.~A.1 and Lemmas~A.2, A.4]{sp}. In that model a
transmission propagates the sender's entire source set. To accommodate a vertex that
sends different cached operands, we fix one chunk, expand each
coalesced message into its constituent transmissions, and run
an auxiliary union process on the same arcs and rounds. Vertex
$v$ starts with the \emph{shadow set} $U(v)=\{v\}$. Each
transmission from $u$ carries a copy of $U(u)$ frozen at the
start of the round, and each receiver adjoins all incoming
sets to its shadow at the end of the round.

Throughout the schedule, every operand held by $v$ has
support contained in $U(v)$. This inclusion holds initially
and survives copying. It also survives reception because the
sender's frozen shadow contains the incoming support, and it
survives local reduction because the receiver's shadow already
contains both supports. Exactness therefore implies $U(v)=V$
at termination for all $v$. The auxiliary sets may overlap,
since they record which sources could have reached a vertex.

Define the \emph{cover number} as the fewest current shadows
whose union is $V$. Starting from $p$, it can drop by at most
one per transmission, even if we process a round's transmissions
in arbitrary order with their payloads frozen. To see this,
take a minimum cover after an update. If it omits the receiver,
the same cover worked before the update. Otherwise, replace
the updated shadow by the receiver's old shadow and the
sender's current shadow. The latter contains the frozen payload,
so the replacement covers all sources with at most one extra
shadow.

Call a vertex \emph{full} when its shadow equals $V$, and let
$\tau$ be the first round in which any vertex becomes full.
Suppose the cover number just before that round is $q\ge2$
and that $z\ge1$ vertices become full in it. The drop in the
cover number requires at least $p-q$ transmissions before
$\tau$. Each of the $z$ vertices must receive at least $q-1$
transmissions in round $\tau$ because its old shadow and the
senders' round-start shadows together cover $V$. Every other
vertex still needs at least one later receipt. Writing
$N_j$ for the number of transmissions of chunk $j$ and
summing over the three intervals, we obtain
\begin{equation}
\begin{aligned}
 N_j&\ge (p-q)+z(q-1)+(p-z)\\
    &=2p-2+(z-1)(q-2)\ge 2p-2 .
\end{aligned}
\label{eq:covercount}
\end{equation}
Weighting by chunk sizes gives $Q=\sum_j w_jN_j\ge2(p-1)M$.
Since $w_j>0$ for every $j$, equality in volume requires
$N_j=2p-2$ for each chunk. Thus all three time intervals
in~\eqref{eq:covercount} attain their respective lower bounds
and $(z-1)(q-2)=0$.

\smallskip
\noindent{\sffamily\bfseries\color{ink}2) Causal in-trees and the adjacent-root exchange.}
Before $\tau$, exactly $p-q$ transmissions lower the cover
number from $p$ to $q$, so each must lower it by one under
every ordering of the frozen transmissions within a round.
We show by induction that after each update the
inclusion-maximal shadows partition $V$ and each part has a
unique holder.

Initially each vertex holds its own singleton. Suppose the
current parts are $P_1,\ldots,P_r$, giving cover number $r$.
The frozen payload lies in some $P_i$ and the receiver's current
shadow in some $P_l$. If $i=l$, the update stays within one
part and cannot reduce the cover number. For $i\ne l$, any
cover of size $r-1$ after the update must use the updated
shadow because the old family required $r$ sets. Covering the
unaffected parts still takes at least $r-2$ other shadows,
leaving the updated shadow alone to cover both $P_i$ and
$P_l$. Disjointness therefore forces the frozen payload to
equal $P_i$ and the old receiver shadow to equal $P_l$. The
sender's current shadow contains the frozen payload, making
the sender the unique holder of $P_i$. The receiver becomes
the sole holder of the union, completing the induction.

Each update thus attaches the tree rooted at the sender to
the tree rooted at the receiver. The sender retains only a
proper subset of the merged part and cannot participate again
in this prefix, since subsequent updates only enlarge the
parts. In particular, a vertex cannot both send and receive
\emph{this chunk} in the same round before $\tau$. Processing
its incoming transmission first would make its frozen outgoing
payload a proper subset of the enlarged part, violating the
equality condition. Several children can therefore send to a
common parent in one round, but the parent must forward in
a later round. This gives $q$ causally ordered in-trees rooted
at the $q$ holders.

In round $\tau$, each newly full vertex receives exactly $q-1$
transmissions, accounting for all traffic of this chunk in the
round. Its old shadow and the $q-1$ frozen shadows cover $q$
disjoint parts. Since each shadow lies in one part, the $q$
shadows must be the $q$ whole parts, one apiece. If $z=1$,
one holder receives all the other parts. If $z>1$, equality
in~\eqref{eq:covercount} forces $q=2$, so only the two unique
holders can become full, each by receiving the other's part.
Hence $z=2$, and the one-hop rule forces a bidirectional
exchange on the edge joining them.

The remaining $p-z$ transmissions after $\tau$ give every
vertex still missing a source exactly one receipt, which must
make it full. Until then, its shadow remains a subset of one
of the old parts. For $q\ge3$, two such subsets cannot cover
$V$. For $q=2$, they could cover $V$ only if they were whole
complementary parts, yet at least one of the two unique
holders became full at $\tau$. Every later sender must
therefore be full at the start of its round. Tracing each
newly full vertex's unique incoming arc back through strictly
decreasing times gives a broadcast forest rooted at the $z$
first full vertices.

The deadline now rules out a single root. If $z=1$, information
from the antipode of the first full vertex must travel distance
$m$ to reach it, so $\tau\ge m$. Broadcasting back to that
antipode then requires $R-\tau\ge m$, giving $R\ge2m$ in
contradiction to~\eqref{eq:budget}. Consequently $q=z=2$.

Translate the root edge to $\{(0,0),(1,0)\}$, interchanging
coordinates first if the edge is vertical. With $d=m/2$, the
largest cyclic distance to the nearer root column is $d-1$
and the largest distance to the root row is $d$. Since vertex
$(d,d)$ attains both maxima, the covering radius is
$(d-1)+d=h$. Every source must reach a root before the
exchange and every vertex must be reached from a root after
it. These two distance constraints and the deadline give
\[
 \tau-1\ge h,\qquad R-\tau\ge h,\qquad R\le2h+1.
\]
Both halves thus have exactly $h$ rounds, placing the exchange
at $\tau=h+1=m$ for every chunk. A path between a farthest
vertex and its root occupies all $h$ rounds in each half, so
each chunk is active in every physical round.

\smallskip
\noindent{\sffamily\bfseries\color{ink}3) Realization with the prescribed payloads.}
To realize these arcs and times with legal operands, let each
nonroot send the aggregate of its reduction subtree. Each
parent can form this aggregate before forwarding because
its child subtrees are disjoint, exclude the parent's own
source, and deliver their aggregates in time. The two root
aggregates then have disjoint supports whose union is $V$.
Each root sends its pre-exchange aggregate and combines
the two values at the end of round $m$, making the complete
result available to both roots. Each broadcast receiver can
replace its cached partial value with this result and copy it
to its children in later rounds.

The assignment preserves the chunk size, arc, and round of
each transmission, hence every $V_{a,t}$. Conversely, it works
for any independently chosen reduction and broadcast forests
with the same two adjacent roots. Each forest has $p-2$ arcs,
so the two forests and the exchange use
$(p-2)+2+(p-2)=2(p-1)$ transmissions per chunk. Superposing
these schedules respects the multiport model and
gives~\eqref{eq:budget}. For any adjacent root pair, such
forests exist by letting each nonroot choose a parent one
step closer to the pair, receive at its distance from the pair
in the outward half, and reverse the order and directions for
reduction.
\end{proof}

The normal form also shows that the infimum $\Lv(m,K)$
in Section~\ref{sec:model} is attained by a finite partition
with positive rational shares. For at most $K$ chunks there
are only finitely many choices of timed forests and root
edges. Once these are fixed, each round peak is the maximum
of linear forms in the shares with coefficients in $\{0,1\}$.
Introducing one upper bound per round turns minimization
of their sum over the closed simplex into a rational linear
program. Each such program admits a rational optimum. Taking
the best of these solutions and dropping any zero shares
gives a feasible partition with at most $K$ positive chunks.

\subsection{Lossless Mirroring and the Cost of Earliest Arrival}
\label{subsec:clocks}
For a given chunk count within budget $K$, Theorem~\ref{th:normal}
leaves four degrees of freedom. The scheduler selects (i) the root
edge used by each chunk in round $m$, (ii) the parent arcs in
both forests, (iii) the transmission times, including whether
a vertex forwards as soon as it can or waits, and (iv) the
size of each chunk in bytes. Before varying the budget, we
test two ways to restrict this search. The first obtains the
broadcast by reversing the reduction in time and direction.
The second fixes each outward arrival at the earliest step
permitted by graph distance, as in the breadth-first broadcast
of~\cite[Prop.~A.6]{sp}.

Number the rounds in each half from $1$ to $h$ in physical
order. The \emph{mirror} of a half replaces each transmission
$(u,v,s)$ by $(v,u,h+1-s)$ in the opposite half. We call a
schedule \emph{mirrored} when its halves are related by this
operation.

\begin{proposition}[Lossless timed mirroring]\label{prop:mirror}
For fixed chunk weights and root edges, the minimum bandwidth
cost over mirrored schedules equals the minimum over all timed
dual-root schedules.
\end{proposition}
\begin{proof}
In a broadcast, each nonroot receives its value before sending
to any child. Reversing both the arcs and the round order
therefore makes it receive from every child before sending its
subtree aggregate to its parent. Simultaneous sends to distinct
children become simultaneous receipts on independent arcs.
The same reversal converts a reduction into a legal broadcast,
since a root ready before the exchange can wait.

Let $U,C,D$ denote the contributions to $L$ of the reduction,
exchange, and broadcast, respectively. Reversing all arcs for
all chunks at once permutes the total loads among equal-rate
links in each round. Each round maximum is therefore preserved,
and reversing the round order leaves their sum unchanged.
Keeping the less costly half and reflecting it gives cost
\[
 2\min\{U,D\}+C\le U+C+D.
\]
Since every mirrored schedule is feasible in the larger class,
the reverse inequality holds between the minima. The choice
of half must be common to all chunks for this argument,
because~\eqref{eq:object} takes the maximum only after adding
their loads on each arc.
\end{proof}

Mirroring thus removes one forest per chunk from the search
while retaining the freedom to wait. To isolate the value of
that freedom, view both halves outward from the exchange,
reversing the reduction as in Proposition~\ref{prop:mirror}.
For a root edge $e=\{u,v\}$ define
\[
 \dist(x,e)=\min\{\dist(x,u),\dist(x,v)\}.
\]
Under the \emph{earliest-arrival clock}, each nonroot $x$
receives the chunk at outward step $\dist(x,e)$. A
\emph{flexible clock} permits later receipt as long as the
parent holds the value at the start of the step and the
broadcast reaches all vertices by step $h$.

\begin{figure}[!htbp]
\centering
\includegraphics[width=\textwidth]{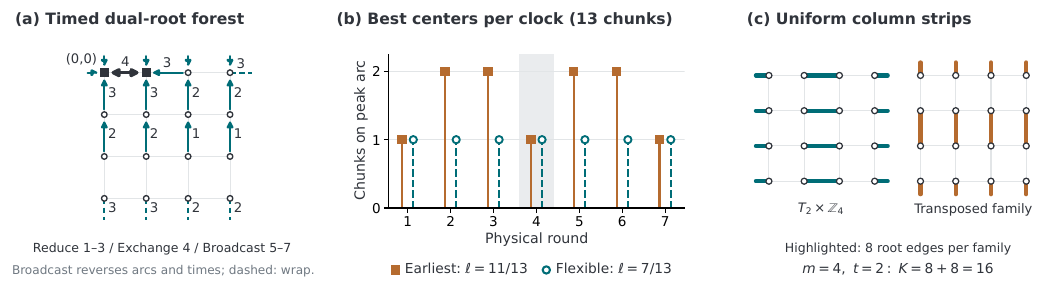}
\caption{Scheduling on $G_4$. (a) The arc labels give the transmission rounds for one chunk.
The two roots collect their subtree aggregates in rounds $1$--$3$
and exchange them in round $4$. Reversing arcs and times gives
the broadcast in rounds $5$--$7$. Dashed segments denote wraparound
links. (b) Peak numbers of equal chunks on a directed arc in each
round for $k=13$. Squares mark earliest arrival and circles mark
flexible timing, with root edges optimized separately for each rule.
(c) For $t=2$, the horizontal root edges starting in
$T_2\times\mathbb Z_4$, $T_2=\{1,3\}$, and their coordinate
transposes give $8+8=16$ chunks in the column-strip construction.}
\label{fig:mechanism}
\end{figure}

\begin{example}[Thirteen equal chunks on $G_4$]\label{ex:g4clocks}
In the seven rounds of Example~\ref{ex:g4}, the path in
Fig.~\ref{fig:mechanism}(a) takes a contribution from $(2,2)$
through $(2,1)$ and $(2,0)$ to $(1,0)$ in the first three
rounds. With the exchange in round $4$, the mirrored broadcast
reaches $(2,2)$ in round $7$, leaving no room to wait on this
path. A neighbor of a root can receive later, however, provided
its descendants are still reached in time.

With $k=13$, Fig.~\ref{fig:mechanism}(b) shows how deferring
nearby arrivals changes the peak number of chunks on an arc.
In physical round order, the earliest-arrival schedule has
peaks $(1,2,2,1,2,2,1)$, whereas the flexible schedule has
peak one throughout. In the flexible schedule, $56$ of the
$78$ distance-one recipients across the chunks receive at the
first outward step, with the remaining $22$ split evenly between
steps two and three. The normalized load falls from $11/13$
to $7/13$ at the same volume and deadline.
\end{example}

The two schedules give upper bounds for their respective
clocks. To establish a strict gap between the optima, we
show that even a different choice of roots and routes cannot
improve either value.

\begin{proposition}[Earliest-arrival separation]\label{th:hall}
On $G_4$ with exactly $13$ equal chunks, $\Le(4,13)=7/13$.
Imposing earliest arrival on both halves raises the minimum
normalized load to $11/13$, even when the root edges and parents
are chosen freely for each chunk.
\end{proposition}
\begin{proof}
Translate any root edge to the edge of Example~\ref{ex:g4},
interchanging coordinates for a vertical edge. The distances
to the nearer root column have multiset $\{0,0,1,1\}$, and
those to row zero have multiset $\{0,1,1,2\}$. Since the
distances add, the shell multiplicities follow from
\[
 (2+2z)(1+2z+z^2)=2+6z+6z^2+2z^3.
\]
Thus the shells at distances $0,1,2,3$ contain $(2,6,6,2)$
vertices. Since earliest arrival informs precisely one shell
at each outward step, the three steps of either half carry
$13(6,6,2)=(78,78,26)$ transmissions, regardless of the root
edges, their multiplicities, or the choice among shortest
paths. Averaging over the $64$ directed arcs and rounding
each average up to an integer in chunk units gives at least
\[
 2\left\lceil\frac{78}{64}\right\rceil+
   \left\lceil\frac{26}{64}\right\rceil=2+2+1=5
\]
peak units per half. The exchange contributes at least one
more, giving $\ell\ge(5+1+5)/13=11/13$. In the earliest-arrival
schedule of Fig.~\ref{fig:mechanism}(b), the three outward
steps occupy $56$, $50$, and $26$ arcs with respective peaks
$2$, $2$, and $1$, while the $13$ distinct root edges occupy
$26$ directed arcs at exchange. Mirroring therefore gives
$S=2(56+50+26)+26=290$ and attains the bound. Imposing earliest arrival
on the broadcast alone still costs at least $(3+1+5)/13=9/13$, since
the reduction contains a three-hop path that uses all its rounds.

Under flexible timing, Theorem~\ref{th:normal} still forces a
peak of at least one chunk in each of the seven rounds. To
verify that the flexible schedule attains this bound, group
receptions by distance $i$ and outward step $s$, obtaining
\[
 \bigl[N_{i,s}\bigr]_{i,s=1}^{3}=
 \begin{pmatrix}
  56&11&11\\
   0&52&26\\
   0& 0&26
 \end{pmatrix}.
\]
The row sums recover the shell counts $(78,78,26)$, while the
column sums give the step counts $(56,63,63)$. Replaying the
parent arcs verifies that the transmissions within each column
use distinct directed arcs, each parent is ready before sending,
and the exchange uses $13$ distinct root edges. The replay
also checks that the mirrored reductions combine disjoint
supports and the broadcasts deliver the full support to every
vertex. With one byte per chunk and $b=1$ byte per second, it
gives
\[
 M=13,\quad R=7,\quad Q=390,\quad L=7,\quad S=390 .
\]
Hence $\ell=7/13$, attaining the unrestricted lower bound.
The ancillary script \texttt{verify\_clocks.py} contains both
$13$-chunk schedules and checks each arc and round, including the
reception counts above.
\end{proof}


Allowing unequal shares still leaves a strict timing gap. For at most
$13$ positive chunks under the two-sided earliest-arrival
clock, each of the four rounds serving a six-vertex shell
carries $6M$ bytes. Each outermost shell round and the
exchange must carry the heaviest chunk, whose size is at
least $M/13$. Averaging over the arcs in each six-vertex
shell round and applying the size bound in the remaining
rounds gives
\[
 \ell\ge 4\frac{6}{64}+\frac{3}{13}
       =\frac{63}{104}>\frac{7}{13}.
\]
Appendix~\ref{app:clock} gives the weighted argument and an
independent matching certificate for the earliest layers.

Proposition~\ref{th:hall} shows why a single distance shell
cannot bound the traffic of a flexible round. In
Example~\ref{ex:g4clocks}, the last step carries $63$
transmissions although only $26$ recipients lie at distance
three. A cumulative bound survives because each nonroot
receives only once and, by outward step $q$, a chunk can
reach only vertices within distance $q$ of its root edge.

Theorem~\ref{th:normal} nevertheless leaves two constraints
that apply to every timing rule. Section~\ref{sec:balance}
uses the fact that only root edges carry traffic in round $m$
to settle both budget envelopes for $K\ge2p$.
At the other end, paths of length $h$ in both halves keep
each chunk active in all $2m-1$ rounds, determining the
minimum load for $1\le K\le2m$ once collisions are avoided.
For $2m<K<2p$, Section~\ref{sec:causal} uses the cumulative
outward neighborhoods, or causal cones, to bound the load.
It then compares the budget required by the longest paths
with the budget achieved by the column strips in
Fig.~\ref{fig:mechanism}(c) to determine the order of the
minimum budget at fixed positive tolerance.

\section{Exact Balance Threshold and Low-Budget Regimes}\label{sec:balance}
We first determine where the two budget envelopes reach the
averaging bound and then work from the opposite end of the
budget range, where a single chunk determines the peak.
Theorem~\ref{th:normal} supplies a different constraint at
each end. In round $m$ every chunk uses only its root edge,
so balancing this round requires enough chunks to cover the
entire torus. At small budgets, we use the fact that a path of
length $h$ in each half keeps the heaviest chunk active in
every round.
Its size alone determines the optimum if we can route the
chunks without collisions.

\subsection{Perfect Balance and the Near-Threshold Spectrum}\label{subsec:zero}
The exchange gives a necessary condition for perfect balance
by fixing the total weight assigned to each root edge. To turn
this condition into an exact budget threshold, we must extend
the edge assignment to timed forests that also balance each
of the other $2h$ rounds.

\begin{theorem}[Exact balance and prescribed counts]\label{th:zero}
The minimum budgets at zero tolerance satisfy
\[
 K^*(m,0)=K_{\mathrm{eq}}^*(m,0)=2p .
\]
For every integer $k\ge1$,
\[
 \Le(m,k)=B \quad\Longleftrightarrow\quad 2p\mid k .
\]
Moreover, for $k=2p-c$ with $c\in\{0,1,2,3,4\}$,
\[
 \Le(m,k)=\frac{p-1}{k}.
\]
\end{theorem}

\begin{proof}
{\sffamily\bfseries\color{ink}1) Saturation of the exchange round.}
Each summand in the identity
\[
 \ell-B=\frac{1}{M}\sum_{t=1}^{R}
 \left(\max_a V_{a,t}-\frac{1}{4p}\sum_a V_{a,t}\right)
\]
is nonnegative, so equality requires all directed arcs to carry
the same load within each round. For an undirected edge $e$,
let $J_e$ index the chunks whose roots are its endpoints.
By Theorem~\ref{th:normal}, each direction of $e$ carries
$\sum_{j\in J_e}w_j$ bytes in round $m$. Since the exchange
sends $2M$ bytes in total, balance requires
\[
 \sum_{j\in J_e}w_j=\frac{2M}{4p}=\frac{M}{2p}
 \quad\text{for every }e.
\]
Because the $2p$ sets $J_e$ are disjoint and nonempty, we have
$k\ge2p$, with equality only if each edge receives a single
chunk of size $M/(2p)$. For $k$ equal chunks the same identity
forces every $J_e$ to have cardinality $k/(2p)$, proving the
necessity of the divisibility condition.

\stephead{2) One timed template per root edge}
We call the root edge and the two timed forests of a chunk
its \emph{template}. To obtain exactly one template per edge
while balancing every round, we exploit the symmetries
\[
 \mathcal G=\{v\mapsto s+\eta Pv:
 s\in\mathbb Z_m^2,\ \eta\in\{-1,1\},\ P\in\{I,J\}\},
\]
where $J(x,y)=(y,x)$. This group has order $4p$ and acts
transitively on directed arcs because the signed permutation
selects the direction and the translation places the tail.
Consequently, assigning equal weights to all $4p$ images of
a template balances every round, as in the symmetrization
of SP-Allreduce~\cite{sp}.

To halve the number of images, fix the root edge
$e_0=\{(0,0),(1,0)\}$. Its orbit contains all $2p$ undirected
edges, so its stabilizer has order two. Its only nonidentity
element is the half-turn
\[
 \sigma(x,y)=(1-x,-y).
\]
Since any symmetry fixing a timed template must preserve
its exchange edge, invariance under $\sigma$ suffices to pair the images. In that case $g$
and $g\sigma$ produce identical templates, and no third map
produces the same image.

We enforce this invariance by assigning each vertex to its
nearer root. Since $m$ is even, $G_m$ is bipartite, so the
distances to the adjacent roots have opposite parities.
They differ by at most one, making the nearer root unique.
For a vertex at distances $i,i+1$ with $i>0$, a shortest path
to the nearer root begins with a neighbor at distance $i-1$
from that root. This neighbor remains on the same side because
it is at least $i$ hops from the other root.

On the side of $(0,0)$, choose such a neighbor as the parent
of each nonroot and apply $\sigma$ to these arcs to obtain all
parents on the opposite side. The strict decrease in distance
toward each root gives two trees of maximum depth $h$. We
schedule each broadcast reception at the receiver's depth,
mirror the broadcast for reduction, and exchange in round $m$.
Because the half-turn interchanges the trees while preserving
all timestamps, we can keep one image from each identical pair
and double its weight without changing any arc load. This
gives the required $2p$ equal chunks, and subdividing each into
the same number of equal parts realizes every multiple of $2p$
at the same load.

\stephead{3) Deleting up to four templates}
Just below the threshold, integrality prevents the sum of the
peaks in chunk units from decreasing. Each half carries
$k(p-2)$ transmissions, and a round with peak $a$ can carry
at most $4pa$. Hence the integer sum of peaks in either half
is at least
\[
\begin{aligned}
 \left\lceil\frac{k(p-2)}{4p}\right\rceil
 &=\left\lceil\frac{p-2}{2}-\frac{c(p-2)}{4p}\right\rceil\\
 &=\frac{p-2}{2}.
\end{aligned}
\]
Here $(p-2)/2$ is integral and $0\le c(p-2)/(4p)<1$, so the
two halves together with one unit for the exchange require
at least $p-1$ peak units.

To attain this bound, start with the balanced $2p$ templates
and delete any $c$ of them. In each noncentral round a deleted
template uses at most $p-2$ arcs, so the deletion affects at
most $c(p-2)<4p$ arcs. At the exchange it affects at most
$2c<4p$ arcs. Thus in every round some arc retains the old
peak count while no count increases, leaving the sum of the
peaks at $2pB=p-1$ in chunk units. Assigning size $M/k$ to
each surviving template gives $\Le(m,k)=(p-1)/k$ for the
prescribed count $k$.
\end{proof}

Both budget envelopes therefore equal $B$ for $K\ge2p$,
and the deletion argument determines the optimum for the
four prescribed counts $2p-c$ immediately below the threshold.
At the opposite end, $1\le K\le2m$, the relevant
constraint is the size of the largest chunk.

\subsection{A Collision-Free Range at Small Budgets}\label{subsec:low}
Equal shares minimize the size of the largest chunk. To make
this size the peak in every round, we give simultaneous
arrivals at each vertex distinct incoming arcs. Once we have
such a broadcast, mirroring guarantees the same property
for the reduction.

\begin{theorem}[Low-budget optimum]\label{th:strip}
For $1\le k\le2m$,
\[
 \Le(m,k)=\La(m,k)=\Lv(m,k)=\frac{2m-1}{k}.
\]
If $M\ge k$ is an integer number of bytes and each chunk must
occupy a positive integer number of bytes, the minimum bandwidth
cost with at most $k$ chunks is
\[
 \frac{2m-1}{b}\left\lceil\frac{M}{k}\right\rceil .
\]
\end{theorem}

\begin{proof}
By Theorem~\ref{th:normal}, the heaviest chunk must be sent
in every round. With at most $k$ chunks, it occupies at least
$M/k$ bytes, or $\lceil M/k\rceil$ in whole bytes. Summing
these peak bounds over $2m-1$ rounds yields the two lower
bounds.

\stephead{Placement and arrival times}
With $d=m/2$, place one horizontal root edge in every row of
each of the two opposite column pairs $\{0,1\}$ and $\{d,d+1\}$.
This maximal separation gives a vertex between the pairs two
horizontal incoming ports, one toward each pair, leaving the
vertical ports free for additional arrivals. At a root column the two
horizontal distances differ by $d-1$, so the groups need ports
simultaneously for only two steps, even though just one
horizontal port is available.

The $2m$ templates are indexed by the column group
$g\in\{0,d\}$ and row $s\in\mathbb Z_m$, with roots $(g,s),(g+1,s)$.
For a fixed target $v=(x,y)$, let $d_C$ be cyclic distance and set
\[
 D_g=\min\{d_C(x,g),d_C(x,g+1)\}.
\]
Template $(g,s)$ informs $v$ at outward time
\[
 t=D_g+d_C(y,s).
\]
Time zero thus identifies the roots. At each $t>0$, we assign
every arrival an arc from a neighbor informed at time $t-1$
in the same template. We can make these choices independently
at each target because distinct targets have disjoint sets of
incoming arcs and following parents strictly decreases time
until a root is reached.

\stephead{Available ports}
The identity $D_0+D_d=d-1$ holds throughout the torus. In
each root column one distance is zero and the other is $d-1$,
whereas in the intervening columns we have
\[
 (D_0,D_d)=
 \begin{cases}
  (x-1,d-x),&2\le x\le d-1,\\
  (2d-x,x-d-1),&d+2\le x\le2d-1 .
 \end{cases}
\]
Whenever both distances are positive, the two horizontal
predecessors therefore lie on opposite sides of $v$. Write
$H_g$ for the port toward the nearer column of the pair when
$D_g>0$, and denote the ports from $(x,y+1)$ and $(x,y-1)$ by
$V_+$ and $V_-$, respectively.

In group $g$, the required vertical distance $j=t-D_g$ gives
arrivals exactly when $0\le j\le d$. At $j=0$, the only
eligible row is $s=y$, so the arrival must use $H_g$, which
exists because $t>0$. For $1\le j<d$, the two rows $y+j$ and
$y-j$ can use $V_+$ and $V_-$, respectively, whereas for
$j=d$ the single antipodal row can use either vertical port.
In both situations $H_g$ is also available whenever it exists.
The allocation now depends on whether the target lies between
the two column pairs or in one of them.

\stephead{Case 1. Both $D_0$ and $D_d$ are positive}
Each group can use its horizontal port for a singleton or
for one member of a pair. In a pair, choosing which member
takes the horizontal port lets us select either vertical
direction for the other member. Thus when both groups have
pairs we can use opposite vertical ports, and the two
horizontal ports are already distinct.

\stephead{Case 2. One horizontal distance is zero}
Let $Z$ denote the group at distance zero and $P$ the group
at distance $d-1$. Only $P$ has a horizontal port, denoted by
$H_P$. The difference of $d-1$ in horizontal distances delays
the first arrival from the farther group until the last two
steps of the nearer group, so only those steps require a joint
allocation.
\begin{itemize}
\item For $1\le t<d-1$, the pair from $Z$ takes $V_+$ and $V_-$.
When $d=2$, this range is empty and the allocation begins at
$t=d-1$.
\item At $t=d-1$, the pair from $Z$ takes both vertical ports,
leaving the singleton from $P$ its horizontal port $H_P$.
\item At $t=d$, the antipodal singleton from $Z$ can take
$V_+$. Since the pair from $P$ has $j=1$, its member from row
$y-1$ can take $V_-$ and the other member can take $H_P$.
\item For $d<t\le2d-1$, only $P$ has arrivals, so a pair
can take both vertical ports and the antipodal singleton
can take $H_P$.
\end{itemize}

\noindent
Reversing all arcs and times carries the collision-free
broadcasts over to the reductions, and the $2m$ distinct
root edges prevent collisions at the exchange. Retaining any
$k$ templates therefore makes the peak in every round equal
to the size of the heaviest chunk, since this chunk remains
active and no arc carries two chunks in a round. Equal shares
attain the normalized bound. For whole bytes, write $M=ak+r$
with $0\le r<k$ and assign $r$ chunks $a+1$ bytes each and the
remaining chunks $a$ bytes each. Since $a\ge1$, this partition
attains the integer optimum with exactly $k$ positive chunks.
\end{proof}

The largest chunk thus determines the optimum throughout
$1\le k\le2m$, while the exchange determines the threshold
for perfect balance. In the intervening range $2m<K<2p$,
a long path can force a peak even as many arcs remain idle.
To bound the resulting excess load, Section~\ref{sec:causal}
tracks how much traffic can use those arcs over successive
rounds.

\section{Causal Granularity Bounds and the Positive-Slack Transition}\label{sec:causal}
In the intermediate range $2m<K<2p$, the bounds from
Section~\ref{sec:balance} account for the heaviest chunk
and the exchange but can miss the cost of idle links in
other rounds. For $2m<k<2p$, a count based on a single
distance shell can also miss traffic. As Proposition~\ref{th:hall}
illustrates, a delayed transmission to a nearby vertex can
share a round with one to a more distant vertex. Two
constraints survive such delays. The first $q$ outward
steps can reach only a bounded neighborhood of the roots, and
the root locations constrain which ports can carry traffic
immediately before and after the exchange. We use these
restrictions to bound the load at a given budget and then invert
the problem to determine how the minimum budget grows with
$m$ at a fixed positive tolerance.

\subsection{Causal Cones and Unused Root Ports}\label{subsec:cones}
We first bound the load for a prescribed count and then
minimize over the counts allowed by the budget. To apply a
single counting argument to both halves, read the broadcast in
its physical order and reverse the arcs and times of the reduction.
In either outward half, each transmission informs exactly one new
nonroot of the chunk in question. This property holds even when
the two forests differ.

\begin{lemma}[Outward causal-cone capacity and boundary root-port deficit]
\label{lem:capacity}
For a root edge, let $n_s$ be the number of vertices at distance
$s$ from its nearer endpoint. Then
\begin{equation}
\begin{aligned}
 n_s&=2+4\min\{s,h-s\},\qquad 0\le s\le h,\\
 v(q)&=\sum_{s=1}^{q} n_s,\qquad v(0)=0,\qquad v(h)=p-2 .
\end{aligned}
\label{eq:shells}
\end{equation}
In either outward half, each chunk uses at most $v(q)$ transmissions
in the first $q$ steps. With $k$ chunks in total, at least
\[
 Z_k=\max\{0,2p-2k\}
\]
directed arcs are idle in the last reduction round, and at least
$Z_k$ are idle in the first broadcast round.
\end{lemma}

\begin{proof}
{\sffamily\bfseries\color{ink}1) Size of the reachable neighborhood.}
By symmetry, take the root edge $\{(0,0),(1,0)\}$. With $d=m/2$,
the distance to this edge is $i+j$, where $i$ measures the
distance to the nearer root column and $j$ the distance to row
zero. Each $i$ from $0$ to $d-1$ occurs twice, whereas the
vertical distances $0,d$ occur once each and $1,\ldots,d-1$
occur twice each. For $0\le s\le d-1$, summing the products of
these multiplicities over $i+j=s$ gives $2(1+2s)$. The map
\[
 (i,j)\longmapsto(d-1-i,d-j)
\]
preserves both multiplicities while sending $s$ to $h-s$,
which yields~\eqref{eq:shells}, including the two roots at $s=0$.
Each of the remaining $p-2$ vertices receives once. Since by
step $q$ a dependency can have crossed at most $q$ edges,
all recipients in this prefix lie in the first $q$ nonroot shells.
Weighting the resulting count by $w_j$ for chunk $j$ and
summing over chunks bounds the prefix volume by $Mv(q)$ bytes.

\stephead{2) Ports next to the exchange}
Let $d_v$ count the chunks for which $v$ is a root, and let
$N_0$ and $N_1$ count the vertices with $d_v=0$ and $d_v=1$,
respectively. In the last reduction round only a root can receive
a chunk, since a nonroot would still have to forward it before
the exchange. Consequently, all four incoming arcs are idle at a
vertex of root degree zero. A vertex of root degree one can
receive only the chunk for which it is a root, and even for
that chunk the arc from its partner root is idle because the
roots belong to distinct trees.

The idle arcs counted at different heads are distinct. To bound
their number, count the two root incidences of each chunk,
which gives
\[
 2k=\sum_{v\in V}d_v\ge N_1+2(p-N_0-N_1).
\]
Thus the number of idle arcs is at least
$4N_0+N_1\ge2N_0+N_1\ge2p-2k$ and is also nonnegative, giving
the deficit $Z_k$. Reversing the broadcast maps its first round
to the last round of a valid reduction with the same roots, so
the deficit applies to the first broadcast round as well.
\end{proof}

In either half, summing the normalized arc averages over all
steps gives
\[
 A=\frac{p-2}{4p},\qquad B=2A+\frac{1}{2p}.
\]
For $x=\max_j w_j/M$, the heaviest chunk forces a peak of
at least $x$ at every step, while Lemma~\ref{lem:capacity} bounds
the sum of the averages over a prefix of length $q$ by
$v(q)/(4p)$. The prefix therefore contributes at least
$qx-v(q)/(4p)$ above the sum of those averages. Since each remaining step
contributes a nonnegative excess, the strongest prefix bounds
the cost of each half from below by $A+D(x)$, where
\[
 D(x)=\max_{0\le q\le h}\left\{qx-\frac{v(q)}{4p}\right\}.
\]

\begin{theorem}[Joint finite-granularity lower bound]\label{th:jointbound}
For exactly $k$ equal chunks define
\begin{equation}
\begin{aligned}
 a_k&=\max_{0\le q\le h}
 \left\{q+\left\lceil\frac{k(p-2-v(q))}{4p}\right\rceil\right\},\\
 a_k^{\mathrm{cen}}&=\left\lceil\frac{k(p-2)+Z_k}{4p}\right\rceil .
\end{aligned}
\label{eq:akequal}
\end{equation}
Then
\[
 \Le(m,k)\ge
 \frac{\lceil k/(2p)\rceil+2\max\{a_k,a_k^{\mathrm{cen}}\}}{k}.
\]
For exactly $2\le k<2p$ chunks of arbitrary positive rational
shares, put
\[
 s_0=h(k-1),\quad f_k=\frac{a_k}{k}-A,\quad
 F_k(x)=f_k-s_0(x-1/k).
\]
Every such schedule satisfies both
\begin{equation}
 \ell\ge\min_{1/k\le x\le1}
 \left[B+x-\frac1{2p}+2\max\{F_k(x),D(x)\}\right]
 \label{eq:joint}
\end{equation}
and
\begin{equation}
 \ell\ge B+\left(\frac1k-\frac1{2p}\right)_+
             +\frac{Z_k}{2pk},\qquad y_+=\max\{y,0\}.
 \label{eq:incidence}
\end{equation}
The larger of these bounds strictly exceeds $B+1/k-1/(2p)$.
For the variable-size bound at $k=1$ use $2h+1$, and for
$k\ge2p$ use $B$. For each budget envelope, minimize the
corresponding prescribed-count bounds over $1\le k\le K$.
\end{theorem}

\begin{proof}
{\sffamily\bfseries\color{ink}1) Integer peaks for equal chunks.}
Measure the peaks in units of one equal chunk. The first $q$
steps contribute at least $q$ units to their sum, yet
Lemma~\ref{lem:capacity} leaves at least $k(p-2-v(q))$
transmissions for the remaining steps. Each unit of peak
capacity accounts for at most $4p$ transmissions. Because the
sum of the remaining peaks is integral, we can round its lower
bound up before maximizing over $q$, obtaining the first
expression in~\eqref{eq:akequal}.

The idle ports give a second bound on the same sum. If the
peaks in a half sum to $a$, they allow at most $4pa$
transmissions. In the step adjacent to the exchange, at least
$Z_k$ arcs are idle even though the peak is at least one unit.
Consequently,
\[
 k(p-2)\le4pa-Z_k,
\]
which gives $a\ge a_k^{\mathrm{cen}}$. We use the larger of the
two bounds for each half. At the exchange, assigning $k$ chunks
to $2p$ possible root edges forces a peak of at least
$\lceil k/(2p)\rceil$. Adding the two halves and the exchange,
which occupy disjoint physical rounds, and dividing by $k$
proves the equal-size bound.

\stephead{2) Comparing two weight assignments}
To transfer the integer bound to variable sizes, fix the timed
templates and write $s_j=w_j/M$, $x=\max_j s_j$, and
$\delta=x-1/k$. Assigning weight $1/k$ to every template gives
a cost of at least $a_k/k$ in each half. We bound the decrease
that restoring the original shares can produce. Since the
deviations from equal shares sum to zero, at most $k-1$ are
positive, and hence
\[
 \frac12\sum_{j=1}^k\left|s_j-\frac1k\right|
 =\sum_{j:s_j>1/k}\left(s_j-\frac1k\right)
 \le(k-1)\delta .
\]
This total variation bounds the absolute change in the share
of any subset of chunks, since the positive and negative
deviations have the same total magnitude.

By Theorem~\ref{th:normal}, each chunk uses a given arc at most
once per round, so the arc load is the sum of the shares of a
subset of chunks. In particular, restoring the original weights
reduces the load on an arc attaining the equal-weight peak by
at most $(k-1)\delta$. Even if another arc now attains the peak,
the sum of the peaks over $h$ steps can decrease by at most
$s_0\delta$. Combining this estimate with the prefix bound
gives a cost per half of at least
\[
 \max\{a_k/k-s_0\delta,A+D(x)\}
 =A+\max\{F_k(x),D(x)\}.
\]
The exchange costs at least $x$, so adding the three
contributions and using $2A=B-1/(2p)$ gives the expression
in~\eqref{eq:joint} at the actual share $x$. Minimizing over
$[1/k,1]$, which contains every feasible value of $x$, makes
the bound independent of the partition.

\stephead{3) The boundary deficit in byte units}
An idle arc falls short of the peak by at least $x$ in
normalized units. Lemma~\ref{lem:capacity} therefore forces a
gap of at least $Z_kx/(4p)$ between the peak and the mean in
each of the two rounds adjacent to the exchange. The exchange
itself contributes at least $(x-1/(2p))_+$ above its mean.
Adding the excesses in these three distinct rounds and using
$x\ge1/k$ yields~\eqref{eq:incidence}. Because a prefix can
already include the step adjacent to the exchange, we use
$a_k$ alone in $f_k$ and take the maximum of~\eqref{eq:joint}
and~\eqref{eq:incidence} to count each excess at most once.

\stephead{4) Exact minimization}
The line $F_k$ decreases, whereas $D$ is the continuous upper
envelope of lines with nonnegative slopes. Where $F_k>D$,
the objective in~\eqref{eq:joint} has slope $1-2s_0<0$. Once
$F_k\le D$, the objective increases strictly, even across the
breakpoints of $D$. A minimum must therefore occur at an
endpoint or where $F_k=D$. At a crossing, at least one prefix
line is active, and solving for its intersection with $F_k$
gives
\[
 x_q=\frac{f_k+s_0/k+v(q)/(4p)}{s_0+q},
 \qquad 0\le q\le h.
\]
Thus $1/k$, $1$, and the values $x_q$ in this interval form a
finite set of rational candidates containing every minimizer.
Evaluating the full maximum at each candidate also accounts
for intersections with inactive lines.

\stephead{5) Strict improvement and budget envelopes}
Since an even square satisfies $p\equiv0$ or $4\pmod 8$,
\[
 \gcd(4p,p-2)=\gcd(8,p-2)=2.
\]
The reduced denominator of $(p-2)/(4p)$ is therefore $2p$,
which makes $k(p-2)/(4p)$ nonintegral for $2\le k<2p$.
Consequently, the $q=0$ term in~\eqref{eq:akequal} gives
$f_k>0$. Since $D(x)\ge0$, the gain over $B+1/k-1/(2p)$
in~\eqref{eq:joint} is at least
\[
 \delta+2\max\{0,f_k-s_0\delta\}.
\]
This function decreases up to $\delta=f_k/s_0$ and increases
thereafter, giving the strictly positive lower bound $f_k/s_0$.

For one chunk, Theorem~\ref{th:strip} gives $2h+1$. At the other
end, for any $k\ge2p$, subdividing positive shares of the
balanced family in Theorem~\ref{th:zero} realizes exactly $k$
variable-size chunks at load $B$. Since a budget permits the
union of the feasible sets for all counts up to $K$, minimizing
the corresponding bounds over these counts proves the claims
for $\La$ and $\Lv$.
\end{proof}

\stephead{Evaluating $D(x)$ and identifying the active bounds}
With $d=m/2$, we can evaluate the prefix envelope by comparing
just two lengths. Increasing the prefix length from $q-1$ to
$q$ changes the expression inside the maximum by
\[
 x-\frac{n_q}{4p}=
 x-\frac{q+1/2}{p}\quad (1\le q\le d-1).
\]
These increments decrease, so a maximizer on $0,\ldots,d-1$ is
\[
 q_0=\min\{d-1,\max\{0,\lfloor px-1/2\rfloor\}\}.
\]
On $d-1,\ldots,h$ the increments are nondecreasing, so a
maximum occurs at an endpoint. Since the value at $q_0$ is
at least that at $d-1$, it suffices to compare $q_0$ and $h$.

For equal chunks, averaging over the full half can conceal an
excess near the roots. Indeed, throughout
\[
 \frac{4ph}{p-2}\le k<\frac{2p}{3}
\]
we have $h/k-A\le0$, yet the $q=1$ term $1/k-6/(4p)$ is
strictly positive. This interval contains integers for every even
$m\ge8$, since $4ph/(p-2)<4m$ and $2m^2/3-4m>1$.

For larger counts, integer rounding can remain effective even
when the prefix excess vanishes. To see where this occurs,
observe that for $m\ge6$,
\[
 \min_{1\le q\le h}\frac{v(q)}q
 =\min\left\{6,\frac{p-2}{h}\right\}=6 .
\]
The endpoints suffice because the shell sizes first increase
and then decrease. Their prefix mean rises during the increasing
part. Once a new shell falls below the preceding mean, each
subsequent shell is at most the updated mean, so the mean
cannot rise again. It follows that $D(1/k)=0$ when $m\ge6$ and
$k\ge2p/3$. For $k<2p$ in this range, the rounding gap
$f_k>0$ in the proof of Theorem~\ref{th:jointbound} still
forces a positive excess. The next example shows how a short
prefix and rounding together can raise the optimum as the
prescribed count increases.

\begin{example}[Prescribed count versus budget on $G_6$]\label{ex:g6}
Take $m=6$, $p=36$, $h=5$, and $k=21$. Since
$\lceil21\cdot34/144\rceil=5$, both the path bound and the
full-half average bound give only five peak units per half,
or $11/21$ in normalized load after including the exchange.
Here $q_0=1$, and the first step yields a larger prefix
excess than the full half. Since this step reaches at most
$v(1)=6$ nonroots per chunk, the $q=1$ term gives
\[
 a_{21}\ge1+\left\lceil\frac{21(34-6)}{144}\right\rceil=6.
\]
The resulting lower bound of $13/21$ from
Theorem~\ref{th:jointbound} is attained by a replayed schedule
with $21$ equal chunks. A second schedule uses only $18$
equal chunks and attains $11/18$, so
\[
 \La(6,21)\le\Le(6,18)\le\frac{11}{18}
 <\frac{13}{21}=\Le(6,21).
\]
Although the extra three chunks reduce the size of a peak
unit, they force an extra unit in each half. A scheduler with a
budget of $21$ can avoid both increases by retaining the
$18$-chunk schedule.
\end{example}

\subsection{Two Timing Rules for Uniform Column Strips}\label{subsec:strips}
Section~\ref{subsec:cones} bounds the load that any schedule
must incur at a given budget $K<2p$. We now fix a relative
tolerance $\varepsilon>0$ and determine the order of the
smallest budget that keeps the load at most $(1+\varepsilon)B$.
At zero tolerance, Theorem~\ref{th:zero} requires all $2p$
root edges. For fixed positive tolerance the fraction of
edges used as roots can tend to zero as the torus grows.

Fix a timing rule and a family of $2p$ templates whose equal-weight
superposition balances all arcs in every round. Draw $k$ templates
independently and uniformly from this family with replacement,
assigning share $1/k$ to each draw. With $R=2m-1$ and $u=\log(8pR)$,
the resulting load satisfies
\[
 \ell\le B+\sqrt{\frac{2RBu}{k}}+\frac{2Ru}{3k}
\]
with probability at least $1/2$. Appendix~\ref{app:sampling}
obtains this guarantee by applying a Bernstein bound to each
directed arc in each round. Taking a union bound over the
$4pR$ events introduces the logarithm in the sufficient budget
$O_\varepsilon(m\log m)$.

We remove the logarithmic factor by keeping all row shifts
at $t$ evenly spaced column offsets and adding the coordinate
transposes, as in Fig.~\ref{fig:mechanism}(c). Using the two
dimension orders in parallel follows earlier torus algorithms
and transposed collective schedules~\cite{jain2010bucket,mclaren2018pincer,hoefler2022hamming,zhao2025direct}.
We use the adjacent-root exchange of~\cite[Prop.~A.6]{sp}.
The timing of the branches determines how the two orientations
share the links. Completing the root row before starting any
vertical branch separates the orientations in every round
and allows us to count the peak loads exactly.

\begin{theorem}[Staged transmission on uniform column strips]\label{th:thin}
Put $d=m/2$. For any integer $1\le t\le m$, put $k=2mt$
and $\delta_t=t\bmod 2$. There is a deterministic schedule of $k$
equal chunks with volume $Q_0$ in $2m-1$ rounds whose
normalized load $\ell_{\mathrm{st}}$ satisfies
\begin{equation}
 \La(m,k)\le\Le(m,k)\le\ell_{\mathrm{st}}
 =\frac{(m-1)(t+1)+\delta_t}{2mt}
 \le\left(1+\frac1t\right)B .
 \label{eq:thin}
\end{equation}
Suppose that, for the first $d-1$ steps of each outward half,
each chunk travels only along the coordinate ring containing
its root edge. Under this restriction, $\ell_{\mathrm{st}}$ is
optimal for exactly $k$ equal chunks. For even $t$, it is
also optimal for at most $k$ chunks of arbitrary positive
rational shares under the same restriction.

For every fixed $\varepsilon>0$, as $m$ grows through even integers,
\[
 K^*(m,\varepsilon)=\Theta_\varepsilon(m),\qquad
 K_{\mathrm{eq}}^*(m,\varepsilon)=\Theta_\varepsilon(m).
\]
At $\varepsilon=0$ both minimum budgets equal $2m^2$.
\end{theorem}

\begin{proof}
{\sffamily\bfseries\color{ink}1) Routes and transmission times.}
For the horizontal root edge $\{(0,0),(1,0)\}$, partition
the columns into the left and right sides
\[
 x=-i\quad\text{and}\quad x=1+i,\qquad 0\le i\le d-1,
\]
respectively, with coordinates modulo $m$. From each root,
extend a path along row zero through the columns on its side.
In each left column, grow branches from row zero of lengths
$d$ and $d-1$ in the positive and negative vertical directions,
respectively. Reverse the lengths on the right. Thus each
antipode belongs to exactly one branch.

In the first $d-1$ outward steps, advance one edge per step
on each horizontal path. At step $d-1+j$, use the $j$th edge
of every vertical branch of length at least $j$, for
$1\le j\le d$. All vertices on row zero are ready before the
vertical transmissions begin. A vertex at horizontal and
vertical distances $i$ and $j>0$ from its nearer root thus
receives at step $d-1+j$, with a delay of $d-1-i$ relative
to its earliest arrival. Every nonroot receives exactly once
by step $2d-1=h$, and each sender is ready before sending.
The forest has $(m-2)+m(m-1)=p-2$ edges. Mirroring the
broadcast for reduction and exchanging both ways in round
$m$ gives $2(p-1)$ transmissions per chunk in $2m-1$ rounds.

\stephead{2) Selecting translations}
Define $T_t\subseteq\mathbb Z_m$ by
\[
 \mathbf{1}_{T_t}(x)=
 \left\lfloor\frac{(x+1)t}{m}\right\rfloor
 -\left\lfloor\frac{xt}{m}\right\rfloor .
\]
The increments are zero or one and sum to $t$ over a period.
For a cyclic interval $I$ of length $j$ starting at $u$,
summing over consecutive integer representatives gives
\[
 |I\cap T_t|=
 \left\lfloor\frac{(u+j)t}{m}\right\rfloor-
 \left\lfloor\frac{ut}{m}\right\rfloor
 \in\left\{\left\lfloor\frac{jt}{m}\right\rfloor,
            \left\lceil\frac{jt}{m}\right\rceil\right\}.
\]
The mean over all starts is $jt/m$, so the maximum is
$\lceil jt/m\rceil$. We take the translations in
$T_t\times\mathbb Z_m$ and apply the coordinate swap $J$
to each translated template to obtain the second orientation.
The $2mt$ templates have distinct root edges.

\stephead{3) Counting the peaks}
Measure load in equal chunks. At every outward step, the two
orientations use different axes, so it suffices to count the
untransposed family. For a target arc with head $(X,Y)$,
a base arc of the same direction with head $(x,y)$ reaches
the target under the unique shift $(X-x,Y-y)$. Every row
shift is available. Thus if there is one such base arc per
column in an interval $I$ and none elsewhere, the count on
the target is $|(X-I)\cap T_t|$. As $X$ varies, $X-I$ runs
over all cyclic intervals of length $|I|$.

Each horizontal step has one base arc of each horizontal
sign, giving peak one. In vertical steps $1\le j<d$, each
sign occurs once in every column, giving peak $t$. At $j=d$,
each sign occurs only on its own side, an interval of length
$d$, giving peak $\lceil t/2\rceil$. The exchange has peak
one since the root edges are distinct. Mirroring preserves
the sum of the peaks, so
\[
 \begin{aligned}
 k\ell_{\mathrm{st}}
 &=2\bigl[d-1+(d-1)t+\lceil t/2\rceil\bigr]+1\\
 &=(m-1)(t+1)+\delta_t .
 \end{aligned}
\]
Using $B=(m^2-1)/(2m^2)$ and $(m-1)(t+1)\ge m\delta_t$ gives
\[
 \frac{\ell_{\mathrm{st}}}{B}-1
 =\frac{m-t}{t(m+1)}+\frac{m\delta_t}{t(m^2-1)}
 \le\frac1t .
\]
The budget envelope permits this exact count, proving~\eqref{eq:thin}.

\stephead{4) Optimality under the ring restriction}
Read the reduction outward by reversing arcs and times.
In either outward half, the first $d-1$ steps each have
peak at least one, since every chunk is active in every round.
During these steps at most $m-2$ nonroots per chunk can
receive on the root ring. At least $m(m-1)$ transmissions
per chunk remain. With $4p$ directed arcs, the integer sum of
the remaining peaks is at least
\[
 \left\lceil\frac{km(m-1)}{4p}\right\rceil
 =\left\lceil\frac{t(m-1)}2\right\rceil
 =(d-1)t+\lceil t/2\rceil .
\]
The schedule meets the bounds for both halves and the exchange.
These bounds apply even if the halves are not mirrors of each other.

For at most $k$ chunks of arbitrary shares, the largest
share is at least $1/k$. This bounds the normalized peak in
each of the $2(d-1)+1=m-1$ prefix and exchange rounds.
In each half, averaging the remaining traffic in bytes over
the arcs gives a contribution of at least $m(m-1)/(4p)$.
Hence
\[
 \ell\ge\frac{m-1}{k}+\frac{m-1}{2m}.
\]
For even $t$ this equals $\ell_{\mathrm{st}}$.

\stephead{5) Minimum budgets}
For $\varepsilon>0$ take $t=\min\{m,\lceil1/\varepsilon\rceil\}$.
At $t=m$ the formula gives $B$, and otherwise
$1/t\le\varepsilon$. Conversely, the largest chunk under
budget $K$ contributes at least $1/K$ in every round.
Combining these bounds yields
\[
 \frac{2m-1}{(1+\varepsilon)B}
 \le K^*(m,\varepsilon)
 \le K_{\mathrm{eq}}^*(m,\varepsilon)
 \le 2m\min\{m,\lceil1/\varepsilon\rceil\}.
\]
The growth rates follow from $15/32\le B<1/2$ for $m\ge4$.
Theorem~\ref{th:zero} gives the zero-tolerance budgets.
\end{proof}

\begin{corollary}[Optima at two prescribed counts]\label{cor:stage-counts}
For $t\in\{m-2,m-1\}$ and $k=2mt$, the optimum without the
ring restriction is
\[
 \Le(m,k)=\frac{mt+1}{k}.
\]
\end{corollary}
\begin{proof}
For $1\le t<m$, each half requires $k(p-2)$ transmissions
by Theorem~\ref{th:normal}. Its peak sum in equal chunks is
at least
\[
 \left\lceil\frac{k(p-2)}{4p}\right\rceil
 =\left\lceil\frac{mt}{2}-\frac{t}{m}\right\rceil
 =\frac{mt}{2},
\]
since $m$ is even and $0<t/m<1$. The exchange adds at least
one. For $t=m-2$ and $t=m-1$, we have $\delta_t=0$ and
$\delta_t=1$, respectively. In both cases
$(m-1)(t+1)+\delta_t=mt+1$, attaining the bound.
\end{proof}

Proposition~\ref{th:hall} compares the optima over all routes
on $G_4$. The next result isolates the effect of timing on
the same routes for every even $m$.

\begin{proposition}[Timing gain on fixed routes]\label{prop:stage-gain}
Keep the root edges, parent arcs and equal shares of the
column strips in Theorem~\ref{th:thin}. With earliest arrival
in both outward halves, the load $\ell_{\mathrm{ea}}$ satisfies
\[
 \begin{aligned}
 k\ell_{\mathrm{ea}}&=(m-1)(t+1)+m-\gcd(m,t),\\
 k(\ell_{\mathrm{ea}}-\ell_{\mathrm{st}})&=m-\gcd(m,t)-\delta_t.
 \end{aligned}
\]
Staging strictly lowers the load for $t<m$. At $t=m$ both
schedules attain $B$.
\end{proposition}
\begin{proof}
In the untransposed base forest, a vertex off row zero now
receives at step $s=i+j$, its distance from the root edge.
For a positive vertical arc the left columns satisfy
$1\le s-i\le d$ and the right columns satisfy $1\le s-i\le d-1$.
There is one such arc per eligible column. Combining the
two sides gives the cyclic interval of head columns (both
endpoints included, with column indices modulo $m$)
\[
 I_s=\begin{cases}
 [1-s,s],&1\le s<d,\\
 [s-d+2,m+d-s],&d\le s\le m-1.
 \end{cases}
\]
Indeed, for $s\ge d$, the left columns run from $d+1$ to
$m+d-s$, and the right columns, if any, run from $s-d+2$
to $d$. The half-turn $\sigma$ gives the same lengths for
negative vertical arcs. The lengths $j_s=|I_s|$ are $2s$
for $s<d$ and $2(m-s)-1$ for $s\ge d$, so they run through
the even integers from $2$ to $m-2$ and then the odd integers
from $m-1$ down to $1$.

For a positive horizontal target arc with head $(X,Y)$,
the untransposed contribution depends only on $X$ since all
row shifts are retained. Its maximum is $\mathbf{1}_{\{s<d\}}$.
The transposed contribution is $|(Y-I_s)\cap T_t|$, with
maximum $\lceil j_st/m\rceil$. Since $X$ and $Y$ vary
independently, both maxima occur together on some arc.
The other directions give the same peak. Using the permutation
of interval lengths and the exchange peak of one gives
\[
 k\ell_{\mathrm{ea}}
 =2\left[d-1+\sum_{j=1}^{m-1}\left\lceil\frac{jt}{m}\right\rceil\right]+1.
\]
Add the sum to its reverse. The terms for $j$ and $m-j$ sum
to $t+1$ unless $m\mid jt$, in which case they sum to $t$.
Exactly $\gcd(m,t)-1$ indices in $1,\ldots,m-1$ are multiples
of $m/\gcd(m,t)$. Thus twice the sum equals
$(m-1)(t+1)-(\gcd(m,t)-1)$. Substitution and~\eqref{eq:thin}
give both formulas. For $t<m$, $\gcd(m,t)\le m/2$ and
$\delta_t\le1<m/2$, proving strict improvement.
\end{proof}

The staged schedule attains the optimal budget order at
fixed positive tolerance. At a prescribed finite count,
other forests and transmission times can yield lower peaks.
Section~\ref{sec:eval} compares explicit schedules with the
finite-budget lower bounds and examines these timing effects.
\section{Schedule Synthesis, Optimality Certificates, and Implementation}\label{sec:eval}
We compare lower bounds with feasible schedules at finite budgets.
We first identify exact optima and the budgets needed to meet
specific tolerances. We then isolate the effects of route selection,
chunk weights and timing, including a paired comparison of the two
timing rules on each sampled set of routes. Finally, we quantify
the implementation overhead that a coarser partition must save
to offset an increase in bandwidth cost.

\subsection{Synthesis, Replay, and Composition}\label{subsec:synthesis}
To certify a point on the load curve, we seek a feasible schedule
that attains a lower bound valid for the full class. By
Theorem~\ref{th:normal} and Proposition~\ref{prop:mirror}, we can
search over the exchange and a single half of a mirrored schedule.
For each chunk, a mixed-integer linear program (MILP) selects a
root edge and one timed parent arc per nonroot in the reduction
forest. Whenever the parent is itself a nonroot, it must transmit
strictly later than its child. This local constraint rules out
cycles and ensures that each aggregate is ready when sent.
Appendix~\ref{app:formulation} gives the formulation and the linearization
for variable chunk sizes.

The unrestricted search considers every undirected edge as a
possible root edge for each chunk. To reduce the search space on
larger instances, we also group templates into orbits under either
a translation subgroup or an affine subgroup generated by a
quarter-turn and a set of invariant translations. We choose one
representative root edge per orbit, optimize the parent arcs and
times of its template, and apply the subgroup to recover the
remaining templates. Because this quotient search restricts the
feasible class, we compare the schedules it produces with the
unrestricted lower bounds. For fixed timed routes, a linear
program can further adjust the weights, after which we round the
allocation to whole bytes and evaluate the actual chunk sizes.

An independent replay checks physical adjacency, byte alignment,
operand availability at the start of each round, the deadline,
and the transmission count of each chunk. To verify that every
source contributes exactly once, it propagates source masks,
requiring disjoint masks at each reduction and full coverage at
every output. We also execute the same transmission list on
61-bit XOR values and exact signed integer sums with three
distinct random seeds, comparing the outputs with direct reductions.

Replay gives an upper bound in the units of~\eqref{eq:object}.
To compare schedules for byte-aligned inputs of sizes $M_1$ and
$M_2$, we take $M=\operatorname{lcm}(M_1,M_2)$ and scale every
operand in schedule $i$ by $M/M_i$. Since all $V_{a,t}$ and $L$
scale by the same factor, both $\ell$ and $\ell/B$ are unchanged.
At this common integer input size, equality between the replayed
upper bound and a lower bound for the full class certifies global
optimality.

\stephead{Combining schedules}
A schedule for one chunk count also supplies upper bounds at other
counts. For a schedule $A$ on $i$ equal chunks, let $N_A(a,r)$ count
its transmissions on arc $a$ in round $r$. Write
\[
 U(A)=\sum_{r=1}^{2m-1}\max_a N_A(a,r)=i\ell(A),
 \qquad E(A)=\{\text{undirected root edges used by }A\}.
\]
Thus $U(A)$ is measured in chunks. We may use several copies of the
same schedule and relabel each copy by a different graph automorphism.
Relabeling acts on all vertices of a template, including its sources,
roots and destinations.

\begin{proposition}[Parallel composition and deletion]\label{prop:composition}
Fix $G_m$ and let $A_j$ be feasible schedules on $i_j$ equal chunks,
$1\le j\le s$. For arbitrary automorphisms $g_j$ of $G_m$, run the
schedules $g_j A_j$ in the same rounds on distinct chunks. Retain
any $k$ complete templates, $1\le k\le\sum_j i_j$, and give each
share $1/k$. The resulting schedule $P$ is feasible and satisfies
\begin{equation}
 k\Le(m,k)\le U(P)\le \sum_{j=1}^{s}U(A_j).
 \label{eq:composition}
\end{equation}
If each component has exchange peak one and the sets $g_j E(A_j)$
are pairwise disjoint, the upper bound decreases by $s-1$.
\end{proposition}
\begin{proof}
An automorphism permutes the physical arcs and preserves adjacency.
The timed dependencies within each template therefore remain valid.
Every retained template still covers all sources, and templates for
different chunks have no data dependencies. Assigning the $k$ templates
to a fresh equal partition of the input covers all coordinates. The
schedule uses $2m-1$ rounds and sends $k\cdot 2(p-1)M/k=Q_0$ byte-hops.
For an integer input size fixed in advance, equal whole-byte chunks
require $k\mid M$.

Deleting templates can only reduce the number of transmissions on
any arc in any round. Hence
\[
 \max_a N_P(a,r)
 \le \max_a\sum_j N_{A_j}(g_j^{-1}a,r)
 \le \sum_j\max_a N_{A_j}(a,r).
\]
Summing proves~\eqref{eq:composition}. In the disjoint case each
undirected root edge serves at most one chunk, so the exchange
peak is one even after deletion, since $k\ge1$. The sum of component
peaks in that round is $s$, giving the claimed saving.
\end{proof}

\stephead{Bounds for all counts}
Let $\mathcal I_m$ be the finite set of available equal-chunk counts,
including one. For each $i\in\mathcal I_m$, let $u_i$ be the smallest
available upper bound on $U$ backed by a feasible schedule of that
size. We start with replayed schedules and the constructions in
Theorems~\ref{th:zero}, \ref{th:strip} and~\ref{th:thin}.
Let $C_m(k)$ be the minimum sum of component bounds over multisets
that supply at least $k$ chunks. With $C_m(0)=0$,
\begin{equation}
 C_m(k)=\min_{i\in\mathcal I_m}
 \bigl\{u_i+C_m(\max\{0,k-i\})\bigr\},
 \qquad \Le(m,k)\le \frac{C_m(k)}{k}.
 \label{eq:coverdp}
\end{equation}
Removing a component of size $i$ leaves a cover of the remaining
demand. Conversely, adjoining this component to any such cover
meets the demand. The recurrence follows, and Proposition~\ref{prop:composition}
gives the inequality after we delete surplus templates. Deletion cannot increase the peak counts, but it changes the chunk size to $M/k$.
To forbid deletion, restrict the minimum to $i\le k$.
For each budget $K$, minimize $C_m(k)/k$ over $1\le k\le K$.
This bounds both budget objectives from above. For variable sizes
we also retain any better feasible value obtained by reweighting.

On $G_6$, records $462$ and $469$ in \texttt{index.csv} have $24$
and $54$ equal chunks and peak sums $13$ and $27$, respectively. Deleting one template from their union
gives $77$ chunks. Each half requires at least
$\lceil77\cdot34/144\rceil=19$ peak units, and the exchange requires
at least $\lceil77/72\rceil=2$. Thus $\Le(6,77)=40/77$.

\stephead{Six optima from disjoint root edges}
The last part of Proposition~\ref{prop:composition} can improve the
additive bound in~\eqref{eq:coverdp}. On $G_8$ the staged construction
uses $43$ peak units for $80$ equal chunks. The $80$-chunk
entry of Table~\ref{tab:relabel} uses records $605$ and $633$, with
$32$ and $48$ chunks and peak sums $17$ and $25$, respectively.
Their sum gives $42$. Relabeling the second schedule by
$(x,y)\mapsto(-y,-x)$ modulo $8$ makes its root edges disjoint from
those of the first. The exchange saves one unit, giving $41$.
Deleting one template also gives an upper bound of $41$ at $79$
chunks. On $G_6$, combine two copies of a $32$-chunk schedule with
peak sum $17$, applying $(x,y)\mapsto(1-y,1-x)$ modulo $6$ to the
second copy. Their root edges are disjoint, giving $33$ units for
$64$ chunks.

Adding a perfectly balanced $2p$-chunk schedule to each of these
three schedules adds exactly $p-1$ units, since its load is constant
across arcs in each round. In all six cases the bound
\begin{equation}
 k\Le(m,k)\ge
 2\left\lceil\frac{k(p-2)}{4p}\right\rceil+
 \left\lceil\frac{k}{2p}\right\rceil
 \label{eq:integerfloor}
\end{equation}
matches the construction. This bound counts the $k(p-2)$
transmissions in each half and the $k$ root edges with multiplicity
in the exchange. We obtain
\[
\begin{aligned}
 \Le(6,64)&=33/64,  &\Le(6,136)&=68/136,\\
 \Le(8,79)&=41/79,  &\Le(8,207)&=104/207,\\
 \Le(8,80)&=41/80,  &\Le(8,208)&=104/208 .
\end{aligned}
\]
Appendix~\ref{app:checks} identifies the templates and gives the
round peaks for independent verification.

\begin{figure}[!htbp]
\centering
\includegraphics[width=\textwidth]{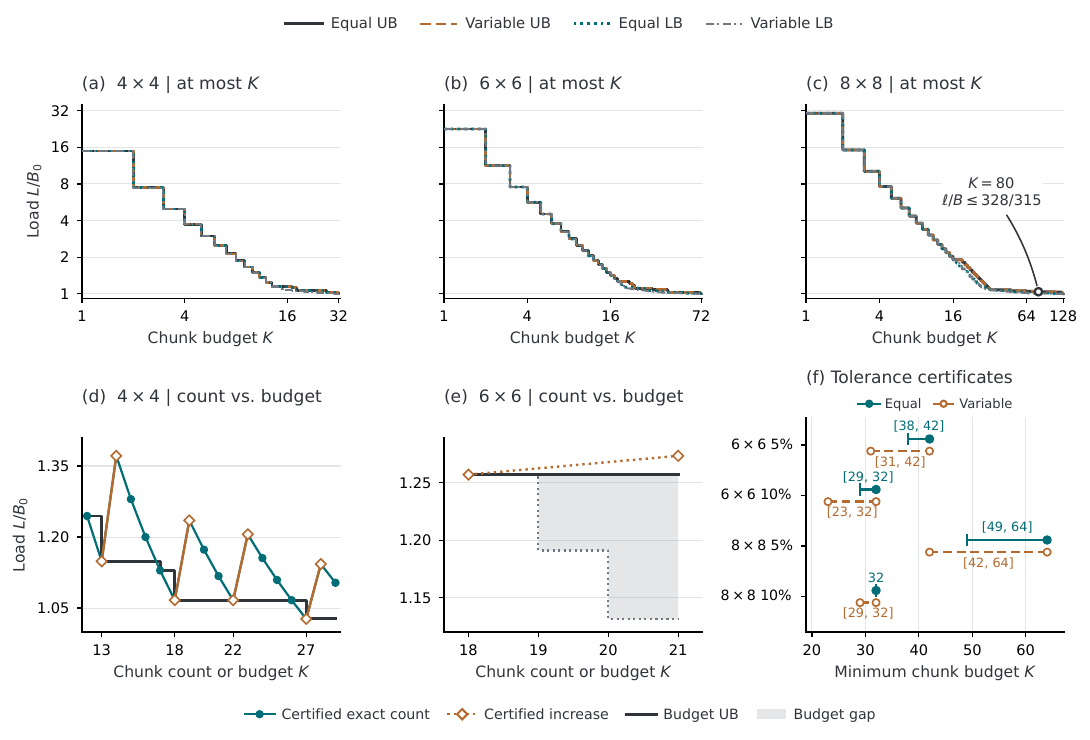}
\caption{Load and chunk budgets with direct and combined schedules.
(a)--(c) Upper and lower bounds on the equal- and variable-size
envelopes, plotted as the load ratio $L/B_0=\ell/B$, for $1\le K\le2p$. At $K=80$ in (c),
$328/315$ is an upper bound on both budget ratios. Equality is
certified for exactly $80$ equal chunks. (d), (e) Prescribed
equal counts and the best available budget bounds. Diamonds join
certified endpoints of an increase. The shaded region in (e)
separates lower and upper bounds for the budget envelope.
(f) Intervals for the minimum budgets at $5\%$ and $10\%$ excess
load. Coincident endpoints certify an exact minimum.}
\label{fig:front}
\end{figure}

\stephead{Certified instances}
For $m\in\{4,6,8\}$, we evaluate the three objectives in
Table~\ref{tab:notation} at each count or budget $1\le K\le4p$.
The replayed schedules meet their lower bounds in $659$ of
$1{,}392$ instances. Direct constructions raise the count to $692$,
including $\Le(6,60)=31/60$ and $\Le(8,112)=57/112$ from
Corollary~\ref{cor:stage-counts}. Parallel composition adds $79$
matches and deletion adds $33$. Including the six relabeled
constructions and applying~\eqref{eq:coverdp} again tightens $72$
upper bounds and brings the total to $810$ matches.
Figure~\ref{fig:front} shows the bounds. Inverting the budget
envelopes gives Table~\ref{tab:threshold}.

\subsection{Finite-Granularity Frontiers and Tolerance Budgets}\label{subsec:frontiers}
The scheduler can always leave additional budget unused, so
both envelopes in Fig.~\ref{fig:front}(a)--(c) decrease or stay
flat until they attain $B$ at $K=2p$, where the load ratios
reach one. Prescribing the exact count introduces a competing
effect. Although each equal chunk contributes a smaller share
$1/k$ as $k$ grows, the peak on an arc must be an integer multiple
of that share. Once the transmissions no longer fit under the
previous peak counts, the sum of the peaks in chunk units must
increase by at least one. This discrete increase can outweigh the
decrease in chunk size.

On $G_4$, Fig.~\ref{fig:front}(d) shows four increases in
$\Le(4,k)$. The certified optima at their endpoints are
\[
\begin{array}{c@{\quad}c@{\qquad}c}
 k\ \text{to}\ k+1 & \Le(4,k) & \Le(4,k+1)\\[2pt]
 13\ \text{to}\ 14 & 7/13 & 9/14\\
 18\ \text{to}\ 19 & 9/18 & 11/19\\
22\ \text{to}\ 23 & 11/22 & 13/23\\
 27\ \text{to}\ 28 & 13/27 & 15/28
\end{array}
\]
For instance, $14$ chunks require $14\cdot14=196$ transmissions
per half, exceeding the $3\cdot64=192$ available with unit peaks.
Each half therefore needs at least one additional peak unit,
which accounts for the jump from seven to nine units. On $G_6$,
Fig.~\ref{fig:front}(e) illustrates the same distinction over
a wider interval. In Example~\ref{ex:g6}, the $18$-chunk schedule
costs $11/18$, strictly below the optimum $13/21$ at $21$ chunks.
Here a budget of $21$ permits a lower load than the prescribed count of $21$.

\begin{table}[!htbp]
\caption{Minimum chunk budgets at relative tolerance $\varepsilon$.
A single value is exact. Brackets give lower and upper bounds.}
\label{tab:threshold}
\centering
\small
\setlength{\tabcolsep}{4pt}
\renewcommand{\arraystretch}{1.13}
\begin{tabular*}{0.88\columnwidth}{@{\extracolsep{\fill}}llccc@{}}
\toprule
$m$ & Chunk sizes & $\varepsilon=0$ & $0.05$ & $0.10$\\
\midrule
4 & Equal & $32$ & $27$ & $18$\\
4 & Variable & $32$ & $[19,27]$ & $[15,18]$\\
\midrule
6 & Equal & $72$ & $[38,42]$ & $[29,32]$\\
6 & Variable & $72$ & $[31,42]$ & $[23,32]$\\
\midrule
8 & Equal & $128$ & $[49,64]$ & $32$\\
8 & Variable & $128$ & $[42,64]$ & $[29,32]$\\
\bottomrule
\end{tabular*}
\end{table}

Such increases explain why the inverse comparison in
Table~\ref{tab:threshold} and Fig.~\ref{fig:front}(f) must account
for every smaller count. For an interval $[K_-,K_+]$, we apply
Theorem~\ref{th:jointbound} to all counts below $K_-$ to exclude
every smaller budget, while a replayed schedule meets the target
at $K_+$. The two endpoints coincide when the first count that
survives the lower bounds admits a verified schedule.

\stephead{An exact fourfold reduction on $G_8$}
Since $B=63/128$, the $10\%$ target is $693/1280$. For $k\le27$,
the active path bound alone gives $\ell\ge15/27>693/1280$.
To exclude $28\le k\le31$ equal chunks, we use the extra
constraint on the first outward step. The $q=1$ term
in~\eqref{eq:akequal} gives
\[
 a_k\ge1+\left\lceil\frac{56k}{256}\right\rceil\ge8,
 \qquad
 \ell\ge\frac{17}{31}>\frac{693}{1280}.
\]
At the next count, the verified $32$-chunk schedule has
$M=131{,}072$ bytes, $R=15$, $S=3520$, and
\[
 \ell=\frac{17}{32},\qquad \frac{L}{B_0}=\frac{68}{63}<1.10.
\]
Thus $K_{\mathrm{eq}}^*(8,0.10)=32$, compared with $128$ at
zero tolerance. At $5\%$ tolerance, the load is at least $25/48$
for any partition into at most $48$ equal chunks,
while a $64$-chunk schedule attains $33/64$. These bounds lie
on opposite sides of the target $1323/2560$, giving $[49,64]$.

\stephead{The role of the root ports on $G_6$}
On this smaller torus, excluding the next few counts requires
the root incidences as well. The $10\%$ target is $77/144$.
For $k\le20$, the path bound gives at least $11/20$, and for
$21\le k\le24$, the first prefix gives at least $13/24$, both
above the target. At $k=25$, the prefix bound gives $a_{25}=6$,
but the $22$ idle ports forced by the root incidences raise
the requirement to
\[
 a_{25}^{\mathrm{cen}}=
 \left\lceil\frac{25\cdot34+22}{144}\right\rceil=7.
\]
For $25\le k\le28$, the numerator $34k+Z_k=32k+72$ increases,
so $\ell\ge15/28>77/144$ throughout. This excludes every
equal-chunk budget below $29$, while a replayed schedule with
$32$ chunks attains $17/32$, yielding the interval $[29,32]$.

\subsection{Isolating Scheduling Degrees of Freedom}\label{subsec:freedom}
\begin{figure}[!htbp]
\centering
\includegraphics[width=\textwidth]{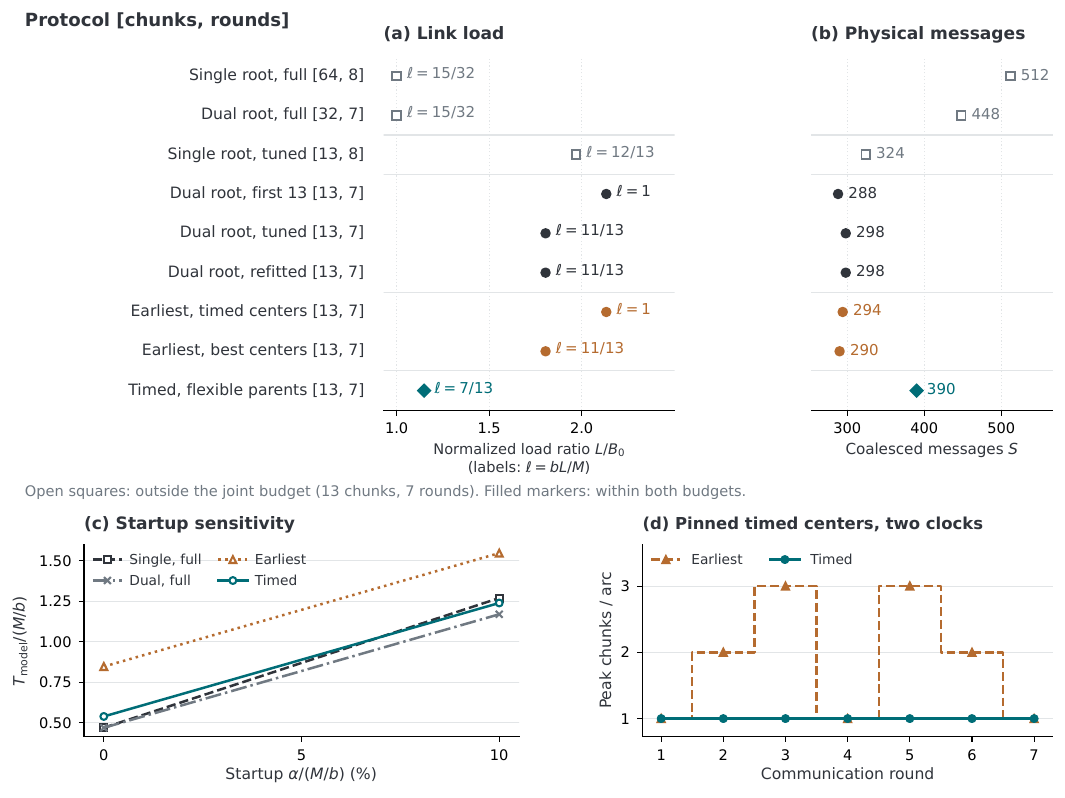}
\caption{Effects of routing, weights, and timing on $G_4$.
(a) The horizontal coordinate is $L/B_0$ and the point labels
give $\ell$. (b) The number $S$ of messages after coalescing.
Brackets list the chunk and round counts. Open squares exceed
at least one of the limits of $13$ chunks and seven rounds.
(c) Modeled time in units of $M/b$ as the startup cost varies.
(d) Peak arc counts in the seven physical rounds with the same
$13$ root edges under the two clocks.}
\label{fig:abl}
\end{figure}

The interior points of Fig.~\ref{fig:front} and
Table~\ref{tab:threshold} reflect joint choices of roots, parents,
and transmission times, with weights also free for variable
sizes. Example~\ref{ex:g4clocks}, for instance, optimizes root
locations separately under each clock. To identify which
choices lower the peak load, Fig.~\ref{fig:abl} compares schedules
on $G_4$ at budget $K=13$ under successive restrictions and
records how often transfers can be coalesced.

\stephead{Template selection and reweighting}
The full $32$-template dual-root family achieves $\ell=15/32$
with $R=7$ and $S=448$, but taking only its first $13$ templates
in lexicographic order raises the load to $\ell=1$. Optimizing
the equal-chunk multiplicities over the entire family, with
repetitions allowed, lowers the load to $11/13$. Refitting the
weights on that support and replaying the integer-byte allocation
leaves the load at $11/13$, with both optimized schedules using
$298$ coalesced messages in Fig.~\ref{fig:abl}(a), (b).
For this fixed set of $13$ templates, \texttt{verify\_clocks.py}
supplies nonnegative arc prices summing to one in each round.
Each template incurs a total price of $11/13$ across its transmissions.
The peak in each round dominates the price-weighted average load,
so any reweighting of these templates has $\ell\ge11/13$.

\stephead{Freedom to choose roots and parents}
For $13$ equal chunks, removing the template restriction still
gives exactly $11/13$ under earliest arrival, even with free
choice of root edges and parents, by Proposition~\ref{th:hall}.
Allowing arbitrary positive weights on at most $13$ chunks under
this clock gives $\ell\ge63/104>7/13$ by Appendix~\ref{app:clock}.
The flexible schedule reaches $7/13$ with equal weights and
mirrored halves, so reweighting alone cannot account for the gain.

\stephead{Changing only the clock at fixed roots}
To separate the timing rule from root placement, fix the $13$
root edges of the flexible schedule and reoptimize all parents
under earliest arrival. Three of these edges share the root
$u=(2,3)$, with partners $(2,0)$, $(2,2)$, and $(1,3)$.
Since $v=(3,3)$ is adjacent to $u$ and two hops from each
partner, all three chunks must use $u\to v$ at the first outward
step. The shell counts of Proposition~\ref{th:hall} force peaks
of at least two and one at the remaining steps, giving a
minimum load of at least
\[
 \frac{2(3+2+1)+1}{13}=1,
\]
and Fig.~\ref{fig:abl}(d) attains this bound. At the same
roots, allowing nodes to wait permits a unit peak in every
round while preserving the mirror relation between halves.

\stephead{Startup cost and message count}
The lower peaks affect execution time through the bandwidth
term, while the round count determines the startup term.
The full single-root orbit uses $64$ chunks, $R=8$,
$\ell=15/32$, and $S=512$. In the units of Fig.~\ref{fig:abl}(c),
each additional round costs $\alpha b/M$, so the full single-root
schedule and the flexible $13$-chunk schedule have equal modeled
time at
\[
 \frac{\alpha b}{M}=\frac7{13}-\frac{15}{32}=\frac{29}{416}.
\]
Above this point the saved round more than offsets the higher
bandwidth cost. Of these two schedules, only the flexible one
satisfies the deadline in~\eqref{eq:budget}.

The benefit of waiting comes with a cost in message count.
The two $13$-chunk schedules in Example~\ref{ex:g4clocks} each
use $2(p-1)k=390$ logical transmissions. In Fig.~\ref{fig:abl}(b),
the earliest-arrival schedule with freely chosen roots combines
simultaneous transfers on the same arc into $290$ messages,
while the flexible schedule uses $390$. With the roots fixed
as in Fig.~\ref{fig:abl}(d), the earliest-arrival schedule
uses $294$ messages. In either comparison, spreading transfers
over more arc--round pairs lowers the peaks but removes
opportunities for coalescing.

\subsection{Separating Timing from Template Selection}\label{subsec:sampling}
We vary the timing rule and the selection of templates separately.
For each $m\in\{4,6,8,10,12,16\}$ and $t=1,\ldots,m$, we choose
$K=2mt$ routes from the $2p$ translated and transposed forests of
Theorem~\ref{th:thin}. We use the deterministic strips, independent
uniform draws with replacement (IID), or a uniform subset without
replacement. Each selection is evaluated twice, once under earliest
arrival and once under staged transmission, with the same root edges,
parents and chunk sizes. The common input size $M=691{,}891{,}200$
bytes is divisible by every tested count.

\begin{figure}[!htbp]
\centering
\includegraphics[width=\textwidth]{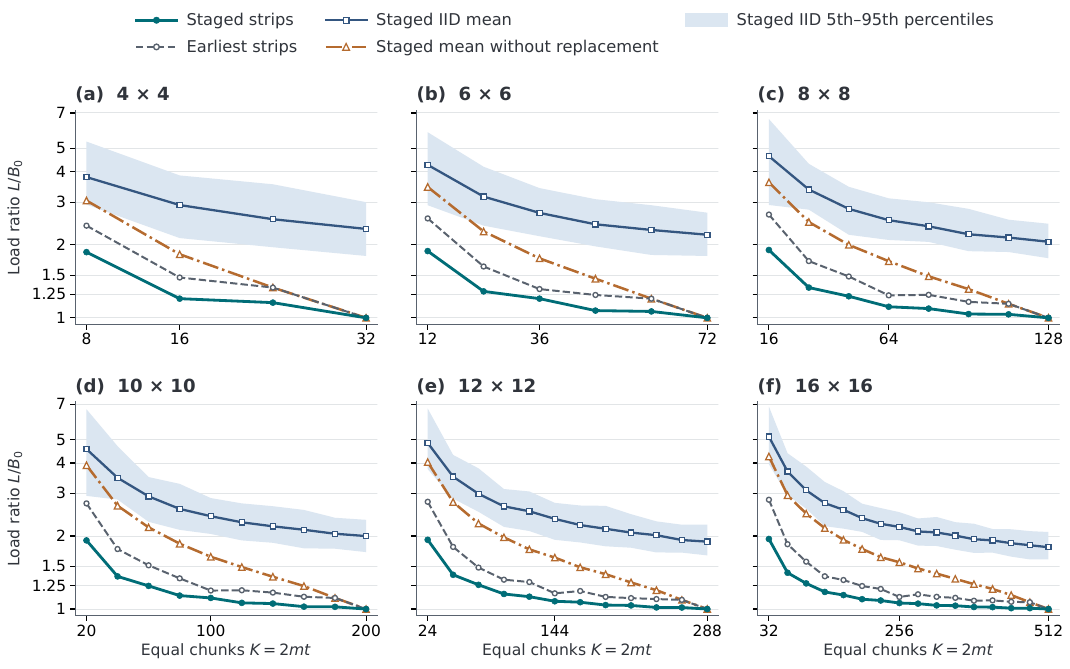}
\caption{Timing and route selection for $K=2mt$ equal chunks.
The two strip curves use identical routes. The random curves show
mean loads under staged transmission over $128$ trials per setting.
Shading spans the empirical 5th to 95th percentiles for IID sampling.
The shared vertical axis shows $L/B_0=\ell/B$ on a logarithmic scale.}
\label{fig:scale}
\end{figure}

Across the $56$ settings we use $128$ trials per random method,
giving $14{,}336$ paired selections and $28{,}672$ random schedules.
We add template loads on each arc before taking the round maximum.
We replayed all $2{,}464$ timed templates and independently checked
$36$ paired mixtures using integer sums and bitwise XOR with three
input seeds. Appendix~\ref{app:checks} gives the sampling protocol.

The two deterministic curves in Fig.~\ref{fig:scale} agree with
Theorem~\ref{th:thin} and Proposition~\ref{prop:stage-gain} at every
count. Staging reduces the load at all $50$ settings with $t<m$,
and both rules attain $B$ at the six full counts. At $m=16$ and
$K=256$, the peak sum falls from $143$ to $135$ chunk units, a
reduction of $8/143$ ($5.59\%$). The message count $S$ falls from
$30{,}208$ to $24{,}064$.

\begin{table}[!htbp]
\caption{Load ratio $\ell/B$ on $G_{16}$ with $256$ equal chunks.
Random entries give the mean and the empirical 5th--95th percentile
interval. The two columns use paired selections.}
\label{tab:timing}
\centering\small
\renewcommand{\arraystretch}{1.15}
\begin{tabular*}{.97\linewidth}{@{\extracolsep{\fill}}lcc@{}}
\toprule
Selection & Earliest arrival & Staged transmission\\
\midrule
Uniform strips & $1.122$ & $1.059$\\
IID & $2.793\ [2.486,3.122]$ & $2.181\ [1.922,2.510]$\\
Without replacement & $1.872\ [1.796,1.937]$ & $1.560\ [1.435,1.671]$\\
\bottomrule
\end{tabular*}
\end{table}

Under staged transmission the strips beat the IID mean at every
setting and the without-replacement mean whenever $t<m$. At $t=m$,
sampling without replacement selects the full family. As
Table~\ref{tab:timing} illustrates, distinct routes alone can leave
the column offsets unevenly distributed. Staging can even raise
the load of an individual random selection. This occurs in $176$
of the $7{,}168$ IID pairs and $35$ of the $7{,}168$ pairs without
replacement. The strict gain in Proposition~\ref{prop:stage-gain}
uses the interval counts of the deterministic strips.
\subsection{From Timed Forests to System Deployment}\label{sec:deployment}
As Section~\ref{sec:intro} explains, larger chunks can improve
DMA efficiency, amortize framing costs, and reduce the number
of static dependencies. The staged strips of Theorem~\ref{th:thin}
guarantee a linear budget at fixed positive tolerance. On $G_8$ with
$32$ chunks, their load is $21/32$, above the $10\%$ target. The
synthesized schedule in Section~\ref{subsec:frontiers} attains $17/32$
and meets that target. The savings from the resulting fourfold
increase in chunk size depend on the runtime. NCCL uses message size when selecting
algorithms and protocols and dynamically schedules chunk sizes and
thread-block counts~\cite{hu2025demystifying,williams2025nccl}. Smaller
chunks can expose more overlap, but framing consumes a larger
fraction of each short transfer, reduction kernels may underfill
their thread blocks, and the plan must track more buffer
offsets and dependencies.

A static compiler can translate a timed forest into GPU
collective operations using the abstractions of MSCCLang or
MSCCL++~\cite{cowan2023mscclang,hwang2026mscclpp} in three steps.
\begin{enumerate}
\item Map ranks to physical coordinates, check that each
directed hop is compatible with the available routes and port
concurrency, and assign aligned offsets to the chunks.
\item Pack compatible transfers sharing an arc and a round,
then emit sends, receives, and reductions with explicit completion
dependencies. In round $m$, both roots must send their pre-exchange
aggregates before combining them with the incoming values.
\item Reuse each temporary buffer only after its final consumer
completes. Check that the dependencies exclude circular waits
and that a value received in one round can be forwarded only
in a later round.
\end{enumerate}
Under complete coalescing, $S$ counts the transfer groups in
the second step, while the runtime determines how many packets,
descriptors, and launches each group requires.

To quantify the savings needed to offset the extra link load,
consider a $256$~KiB vector per vertex on $G_8$. The balanced
$128$-chunk schedule uses $2$~KiB per chunk, while the verified
$32$-chunk schedule uses $8$~KiB. Both use $15$ rounds and
volume $Q_0$, so their startup costs agree and the difference
in modeled time comes from their respective normalized loads
of $63/128$ and $17/32$. At $\alpha=1\,\mu\mathrm{s}$,
substituting the one-way link rates into
$T_{\mathrm{model}}=\alpha R+(M/b)\ell$ with $b$ expressed
in bytes per second gives
\[
\begin{array}{c@{\qquad}cc}
 \text{Link rate} & 128\ \text{chunks} & 32\ \text{chunks}\\[2pt]
 100~\mathrm{Gb/s} & 25.32~\mu\mathrm{s} & 26.14~\mu\mathrm{s}\\
 400~\mathrm{Gb/s} & 17.58~\mu\mathrm{s} & 17.79~\mu\mathrm{s}
\end{array}
\]
Quadrupling the chunk size thus adds $5M/(128b)$ to the
modeled time. To break even, the coarser schedule must save
$0.8192\,\mu\mathrm{s}$ and $0.2048\,\mu\mathrm{s}$ at the two link
rates, respectively, through reduced framing, alignment, and
dependency overhead. These thresholds translate a change in
chunk budget into a target for the runtime.

\section{Scope Beyond Even Square Tori}\label{sec:scope}
The two ends of the budget curve depend on different features
of the torus. At small budgets, a longest path forces the heaviest
chunk to transmit in every round. At perfect balance, the
root edges must cover the network in the exchange round. To separate the roles
of even side length, equal sides, and dimension, we first
determine which edges can carry the exchange under the shortest
deadline.

The cover argument in Theorem~\ref{th:normal} uses only causality
and minimum volume. Geometry enters when the deadline rules
out a single root and fixes the two halves of a dual-root
schedule. Consider the Cartesian product
$\mathop{\square}_{i=1}^{d}C_{m_i}$ with $m_i\ge3$.
Because cyclic distances add over coordinates, its diameter is
\[
 H=\sum_{i=1}^d\left\lfloor\frac{m_i}{2}\right\rfloor .
\]
A single root needs $H$ rounds in each direction. For an
adjacent pair along axis $i$, deleting the edge joining the
roots from the corresponding cycle leaves a path of length
$m_i-1$ with a root at each end. The greatest distance to the
nearer endpoint along this axis is thus $\lfloor(m_i-1)/2\rfloor$.
Since all other coordinates can simultaneously attain their
greatest distances, the covering radius extends the equal-sided
identity in~\cite[Cor.~A.5]{sp} to
\[
\begin{aligned}
 \rho_i&=H-\left\lfloor\frac{m_i}{2}\right\rfloor+
                 \left\lfloor\frac{m_i-1}{2}\right\rfloor\\
 &=\begin{cases}
 H-1,&m_i\ \text{even},\\
 H,&m_i\ \text{odd}.
 \end{cases}
\end{aligned}
\]

A dual-root chunk needs at least $\rho_i$ rounds on each side
of its exchange. At minimum volume and deadline $2H-1$, only
an even axis can therefore host the root edge, and the exchange
must occur in round $H$. If every side is odd, no edge meets
that deadline, and a single root with a shortest-path tree in
each direction attains the minimum of $2H$ rounds, as in the
equal-sided case of~\cite[Thm.~4.2]{sp}. With mixed parity, an
edge on an even axis attains $2H-1$ rounds, yet every arc on
an odd axis is idle during the exchange. No increase in the
chunk budget can then yield perfect balance at that deadline.

When all sides are even, the tight deadline again forces a pair
of timed forests with a common root edge. The longest paths
still occupy every round, and mirroring remains lossless when
opposite directions of each link have equal rates, because arc
reversal preserves the transfer time. On a rectangular torus with unequal side lengths,
swapping coordinates is no longer an automorphism. Covering
every edge at the exchange remains necessary, but the argument
in Theorem~\ref{th:zero} that extends balance to all other rounds
relies on that symmetry. The rectangular construction
of~\cite[Thm.~6.1]{sp} addresses the $2H$-round deadline.

A $d$-dimensional torus with even side length $m$ in every
dimension has $p=m^d$ vertices and $dp$ undirected edges.
Perfect balance requires all $dp$ edges to carry traffic in the
exchange round. Since each chunk uses one root edge, at least
$dp$ chunks are necessary.

\section{Conclusion}\label{sec:conclusion}
On an even square torus, minimum communication volume and the
$2m-1$ round deadline force a timed dual-root forest structure.
All chunks exchange partial reductions in round $m$. Perfect
balance requires all $2m^2$ undirected edges to carry traffic in
that round. A forest invariant under the half-turn that swaps the
roots attains this threshold with one equal chunk per edge.
The minimum loads under equal-size and variable-size budgets
coincide for $1\le K\le 2m$ and for $K\ge 2m^2$.

For every fixed $\varepsilon>0$, the heaviest chunk is active in
every round, forcing the budget to grow at least linearly in $m$.
Staged strips attain this order with at most
$2m\min\{m,\lceil1/\varepsilon\rceil\}$ equal chunks.
This upper bound is $o(m^2)$ whenever $m\varepsilon\to\infty$.
Delaying the branches on these strips preserves the routes and
the deadline while reducing the peak sum by
$m-\gcd(m,t)-(t\bmod 2)$ chunk units.
Under the initial ring restriction the construction is optimal for
exactly $2mt$ equal chunks. For even $t$ the same optimum holds with
at most $2mt$ variable-size chunks under that restriction.
At $t=m-2,m-1$ the prescribed equal-count optimum holds even without
the restriction.

Increasing the prescribed count can raise a round peak by a whole
chunk. When that jump outweighs the decrease in chunk size, leaving
part of the budget unused lowers the load. When two schedules each
have an exchange peak of one, an automorphism that separates their
root edges keeps the combined exchange peak at one. This saves one
unit in the $80$-chunk construction on $G_8$. Together with parallel
composition and deletion, the six optima from relabeling bring the
number of certified instances to $810$ out of $1{,}392$.

\FloatBarrier
\clearpage
\appendix
\renewcommand{\thesection}{\Alph{section}}
\renewcommand{\thesubsection}{\thesection.\arabic{subsection}}
\titleformat{\section}{\large\sffamily\bfseries\color{ink}\raggedright}{\textcolor{accent}{Appendix~\thesection}}{0.7em}{}
\titleformat{\subsection}{\sffamily\bfseries\color{accent}\raggedright}{\thesubsection}{0.65em}{}
\section{Exact MILP Formulation for Timed Mirrored Forests}\label{app:formulation}

Under the volume and round constraints, each chunk reduces
along two trees, exchanges partial results between adjacent
roots, and broadcasts the full result. Although Theorem~\ref{th:normal} permits different forests in the two halves,
Proposition~\ref{prop:mirror} lets us mirror the cheaper half across all chunks
without increasing the load. We therefore model only the root
edge and the reduction forest of each chunk, retaining the
transmission times to allow a vertex to buffer a complete
subtree aggregate before forwarding it.

\stephead{Choosing roots and parents}
Let $E$ denote the undirected edges and $N(u)$ the neighbors of
vertex $u$. For each chunk $j$, the binary variable $z_{j,e}$
selects the exchange edge and the binary variables $y_{j,u}$
mark its endpoints as roots. We enforce this relation by
\begin{equation}
 \sum_{e\in E}z_{j,e}=1,\qquad
 y_{j,u}=\sum_{e\ni u}z_{j,e}\quad (u\in V).
 \label{eq:roots}
\end{equation}
For $v\in N(u)$ and $1\le t\le h$, let $x_{j,u,v,t}$ be one
if $u$ sends its aggregate for chunk $j$ to $v$ in reduction
round $t$, and zero otherwise. The two constraints
\begin{align}
 \sum_{v\in N(u)}\sum_{t=1}^h x_{j,u,v,t}
   &=1-y_{j,u},\label{eq:oneparent}\\
 x_{j,u,v,t}
   &\le y_{j,v}+\sum_{s=t+1}^h\sum_{w\in N(v)}x_{j,v,w,s}
   \label{eq:later}
\end{align}
apply to all admissible indices, with the sum over $s$ empty
when $t=h$.

Equation~\eqref{eq:oneparent} assigns each nonroot exactly one
parent and each root none. If an arc enters a nonroot $v$ in
round $t$, then~\eqref{eq:later} places the unique transmission
from $v$ strictly after $t$. Times thus increase along every
directed path, ruling out cycles. Since only the two selected
roots have no outgoing arc, each path terminates at one of
them, and grouping vertices by their terminal root gives the
two in-trees.

The same constraints ensure that each operand is ready when
sent. Every child transmits before its parent forwards, and
the unique path from each nonroot to its root makes sibling
subtrees disjoint. Induction from the leaves therefore gives
each vertex the aggregate of precisely its subtree before it
sends. Once the roots exchange their disjoint aggregates in
round $m=h+1$, reversing each reduction arc and scheduling
it in round $2m-t$ delivers the full result to every vertex.
This accounts for $(p-2)+2+(p-2)=2(p-1)$ transmissions per
chunk. Conversely, the root edge, parent arcs, and transmission
times of any timed mirrored forest
satisfy~\eqref{eq:roots}--\eqref{eq:later}.

\stephead{Measuring peak loads}
With $s_j=w_j/M$, let $P_t$ bound the normalized load on each
directed arc in reduction round $t$ and $C$ the normalized
load on each arc during the exchange. These bounds require
\begin{align}
 P_t&\ge\sum_j s_j x_{j,u,v,t}
     &&(v\in N(u),\ 1\le t\le h),\label{eq:pt}\\
 C&\ge\sum_j s_j z_{j,e} &&(e\in E).\label{eq:center}
\end{align}
Since both directions of a selected root edge carry the same
share, one inequality per undirected edge suffices
in~\eqref{eq:center}. Mirroring preserves the reduction peaks
in reverse order, so the objective is
\begin{equation}
 \min\ \left(2\sum_{t=1}^h P_t+C\right).
 \label{eq:milp}
\end{equation}
Because each chunk uses a given arc at most once per round,
we can restrict $P_t$ and $C$ to $[0,1]$. Minimization makes
these bounds tight in every round.

\stephead{Prescribed counts and variable shares}
Setting $s_j=1/k$ for $1\le j\le k$ yields $\Le(m,k)$, and
minimizing over $k=1,\ldots,K$ gives $\La(m,K)$. For
$\Lv(m,K)$, we instead allocate $K$ slots and require
\[
 s_j\ge0,\qquad \sum_{j=1}^K s_j=1.
\]
We can assign any feasible forest to a zero-share slot and
discard it after optimization. Conversely, padding a schedule
of fewer than $K$ chunks with zero-share slots implements the
budget without imposing a positive lower cutoff on the shares.

For each product $s_j d$ in~\eqref{eq:pt} or~\eqref{eq:center},
where $d$ is a binary arc or edge choice, introduce a separate
continuous variable $q$ and impose
\begin{equation}
 0\le q\le d,\qquad q\le s_j,\qquad q\ge s_j-(1-d).
 \label{eq:product}
\end{equation}
For $d=0$, the first pair of bounds forces $q=0$, while
for $d=1$, the last two inequalities force $q=s_j$. Thus the
replacement is exact for every feasible binary assignment.

\stephead{Rationality and byte alignment}
Fixing the binary variables leaves a bounded polytope with
rational coefficients, so each feasible assignment admits
an optimal vertex with rational coordinates. Since there are
only finitely many assignments for fixed $m$ and $K$, we can
select the best such vertex and drop all zero shares to obtain
an optimum with positive rational shares. Thus optimizing
over real shares in the MILP leaves $\Lv(m,K)$ unchanged.

Let $D$ be the least common multiple of the denominators of these
shares in lowest terms. For any positive multiple $M$ of $D$, the
sizes $Ms_j$ are integers and realize the same normalized load.
For a prescribed integer $M$, this particular optimum is realizable
in whole bytes exactly when $D\mid M$. If the condition fails, one
must check other optima or impose integral byte sizes directly.

\section{Strict Separation Under Earliest-Arrival Clocks}\label{app:clock}

To isolate the value of waiting in Appendix~\ref{app:formulation},
we now require each broadcast reception to occur at the first
step allowed by graph distance from the root edge. Applying
the same rule to the reduction with time and arc directions
reversed fixes the number of transmissions per chunk in each
round, even when root edges, parents, and shares vary freely.

\stephead{A bound for arbitrary positive shares}
On $G_4$, translate the root edge to $\{(0,0),(1,0)\}$,
first exchanging coordinates if it is vertical. The distances
to the nearer root column are $0,0,1,1$ and those to row zero
are $0,1,2,1$. Since horizontal and vertical distances add,
the coefficient of $z^t$ in
\[
 (2+2z)(1+2z+z^2)=2+6z+6z^2+2z^3
\]
counts vertices at distance $t$ from the root edge, with
the constant term counting the two roots. A chunk of share
$s_j$ thus contributes $(6s_j,6s_j,2s_j)$ to the three broadcast
rounds in units of $M$ bytes and the reverse sequence to the
reduction rounds.

Summing over $j$ and using $\sum_j s_j=1$ gives the seven
round totals in chronological order, including both directions
of the exchange,
\[
 (2,6,6,\ 2,\ 6,6,2).
\]
Each of the four rounds of total load six has a peak of at least
$6/64$ because the torus has $64$ directed arcs. The other
three rounds all carry the largest chunk, which must reach
the farthest shell in each outward reading and cross its root
edge at the exchange. With at most $13$ positive shares, the
largest is at least $1/13$. Adding the bounds over these two
disjoint sets of rounds gives
\begin{equation}
 \ell\ge 4\left(\frac{6}{64}\right)+\frac{3}{13}
      =\frac{63}{104}>\frac{7}{13}.
 \label{eq:clock}
\end{equation}
The flexible schedule in Example~\ref{ex:g4clocks} attains
$7/13$, so the gap persists even if we jointly optimize roots,
routes, and positive weights under both earliest-arrival clocks.

\stephead{The integer peak for equal chunks}
For exactly $13$ equal chunks, a round of total load six
contains $78$ transmissions. Since the peak is an integer in
chunk units, it is at least $\lceil78/64\rceil=2$. Including one
unit for each of the remaining three rounds gives
\[
 \ell\ge \frac{4\lceil78/64\rceil+3}{13}=\frac{11}{13}.
\]
The earliest-arrival witness in Proposition~\ref{th:hall}
attains this bound. Both counting arguments allow repeated root
edges and all choices among shortest paths.

\subsection{Independent Layer-Matching Certificate}\label{app:matching}

A separate matching test identifies the port conflicts that
prevent a unit peak throughout the earliest broadcast and
the exchange. A unit exchange peak requires the $13$ chunks
to use distinct root edges among the $32$ undirected edges.
Let $X_e\in\{0,1\}$ indicate whether edge $e$ is selected.
We test whether a selection with $\sum_e X_e=13$ can assign
distinct incoming arcs to all simultaneous receptions.

\stephead{A matching test at one vertex}
Write $\dist(v,e)$ for the minimum distance from $v$ to either
endpoint of $e$. For fixed target $v$ and step $t\in\{1,2,3\}$,
the edges that require a reception are those with $\dist(v,e)=t$
and $X_e=1$. Identify each input port with its neighboring vertex.
The eligible ports for such a reception are
\[
 P(e,v)=\{u\in N(v):\dist(u,e)=t-1\}.
\]
For each nonempty $D\subseteq N(v)$, collect all root edges that
would force the reception to use a port in $D$,
\[
 H(v,t,D)=\{e:\dist(v,e)=t,\ P(e,v)\subseteq D\}.
\]
A unit-peak assignment exists at $(v,t)$ exactly when
\begin{equation}
 \sum_{e\in H(v,t,D)} X_e\le |D|
 \qquad(\varnothing\ne D\subseteq N(v)).
 \label{eq:hall}
\end{equation}
Necessity follows because the selected edges in the sum must
use distinct ports of $D$. Conversely, given any nonempty set
of requested receptions, let $D$ be the union of their eligible
ports. All these requests contribute to the left side
of~\eqref{eq:hall}, so their number cannot exceed the size
of the union. Hall's matching theorem then assigns distinct
ports to all requested receptions.

The local assignments are compatible because different targets
use disjoint sets of incoming arcs. Each chosen predecessor lies
one layer closer to the root edge, so induction over $t$ ensures
that it holds the result before sending. The assignments thus
give a legal earliest broadcast whose reflection is a feasible
reduction.

\stephead{Eliminating infeasible root sets}
Enumerate the $15$ nonempty subsets of the four ports at each
$(v,t)$. For identical sets $H=H(v,t,D)$ retain the smallest
right-hand side $b_H$, and discard any inequality with
$|H|\le b_H$. This leaves $304$ distinct inequalities. Their
multiplicities give a check on the enumeration,
\[
\begin{array}{c@{\quad}rrrrr}
 (|H|,b_H)&(3,1)&(6,2)&(6,3)&(9,3)&(12,4)\\
 \text{Count}&64&96&64&64&16 .
\end{array}
\]
Number the vertices by $x+4y$ and visit them in increasing
order, listing at each vertex the edge in the positive $x$
direction followed by the edge in the positive $y$ direction.
By edge transitivity, we can fix the first edge in the selection.

At each search state let $\mathcal S$ be the selected edges and $U$ the
edges still available. Initially $\mathcal S$ contains just the first edge
and $U$ contains all others. For every set with $|H\cap\mathcal S|=b_H$,
remove $H$ from $U$. No feasible extension can add another edge
from such a saturated set. Close the state if $|\mathcal S|+|U|<13$,
and accept if $|\mathcal S|=13$. Otherwise choose an edge $e\in U$
maximizing
\[
 \sum_{\substack{H\ni e\\ |H\cap\mathcal S|=b_H-1}} |H\cap U|,
\]
breaking ties by the smaller edge index. Remove $e$ from $U$
and explore both choices, first adding $e$ to $\mathcal S$ and then
excluding it. This order favors edges that would saturate sets
containing many available candidates.

Both children preserve feasibility of the selected set and
together cover every extension of their parent. Of the $165$
states visited, all $83$ leaves close by the cardinality test
and the remaining $82$ states each have two children. Hence
no size-$13$ set satisfies~\eqref{eq:hall}, independently ruling
out a unit peak in every earliest layer together with a unit
exchange peak. The script \texttt{verify\_layer\_matching.py}
reproduces this enumeration.

\section{Concentration Bound for Independent Template Sampling}\label{app:sampling}

The argument applies to any balanced family of $2p$ timed
templates, including the families in Theorem~\ref{th:zero} and the full
strips in Theorem~\ref{th:thin}. Translations and changes
of orientation generate these families, as in SP-Allreduce~\cite{sp}.
We fix the timing throughout a sample and first bound the load of a
single arc in a single round.

\stephead{A single arc in a single round}
Draw $k$ templates independently and uniformly with replacement
from this family, assigning each a share
of $1/k$, and set $R=R_0=2m-1$. For an arc $a$ and a round $r$,
let $I_i$ indicate whether the $i$th draw uses $a$ in round $r$.
Each template uses the arc at most once in that round, so the
indicators $I_i$ count individual transmissions. They are
independent Bernoulli variables with a common mean $\mu_r$
that is independent of $a$ by perfect balance.
The full family has normalized cost $B$, so
\[
 \sum_{r=1}^{R}\mu_r=B.
\]
Write $X=\sum_{i=1}^k I_i$ and $v=k\mu_r$. When $v=0$, $X=0$
almost surely. For $v>0$ and $0<\lambda<3$, the moment generating
function of one centered draw satisfies
\begin{equation}
\begin{aligned}
 \mathbb E e^{\lambda(I_i-\mu_r)}
 &=e^{-\lambda\mu_r}\bigl[1+\mu_r(e^\lambda-1)\bigr]\\
 &\le\exp\{\mu_r(e^\lambda-1-\lambda)\}\\
 &\le\exp\!\left\{\frac{\mu_r\lambda^2}{2(1-\lambda/3)}\right\}.
\end{aligned}
\label{eq:mgf}
\end{equation}
The first inequality follows from $1+y\le e^y$. For the
second, use $n!\ge2\cdot3^{n-2}$ for $n\ge2$, since equality
holds at $n=2$ and each subsequent factor is $n+1\ge3$.
Consequently,
\[
 e^\lambda-1-\lambda
 \le\frac{\lambda^2}{2}\sum_{j=0}^{\infty}(\lambda/3)^j
 =\frac{\lambda^2}{2(1-\lambda/3)}.
\]
Independence lets us multiply the bounds in~\eqref{eq:mgf}.
Applying Markov's inequality to $e^{\lambda(X-v)}$ then gives,
for $z>0$,
\[
 \Pr\{X-v\ge z\}
 \le\exp\!\left\{-\lambda z+
         \frac{v\lambda^2}{2(1-\lambda/3)}\right\}.
\]
The choice $\lambda=z/(v+z/3)$ lies in $(0,3)$ and yields the
Bernstein bound
\begin{equation}
 \Pr\{X-v\ge z\}\le
 \exp\!\left\{-\frac{z^2}{2(v+z/3)}\right\}.
 \label{eq:bernstein}
\end{equation}

\stephead{Simultaneous control of the round peaks}
Take $u=\log(8pR)$, with the natural logarithm, and set
$z=\sqrt{2vu}+2u/3$. Since
\[
 z^2-2u(v+z/3)=\frac{2u}{3}\sqrt{2vu}\ge0,
\]
the probability in~\eqref{eq:bernstein} is at most $e^{-u}$,
which also holds for $v=0$. Because the maximizing arc can
depend on the sample, we apply a union bound over all arcs
and rounds to obtain
\[
 \Pr\{\text{at least one violation}\}
 \le 4pR e^{-u}=\frac12.
\]
No independence between different arc--round pairs is required.

On the complementary event, every count satisfies its bound
simultaneously. Because all arcs in the same round have the
same mean, the right-hand side is common to all of them.
Dividing each count by $k$ and maximizing over the arcs in
round $r$ therefore gives
\[
 \max_a\frac{V_{a,r}}{M}
 \le\mu_r+\sqrt{\frac{2\mu_r u}{k}}+\frac{2u}{3k}.
\]
In the sum over rounds, only the square-root term depends
nonlinearly on the round means. Cauchy--Schwarz gives
\[
 \sum_{r=1}^R\sqrt{\mu_r}
 \le\sqrt{R\sum_{r=1}^R\mu_r}=\sqrt{RB}.
\]
Consequently, with probability at least $1/2$,
\begin{equation}
 \ell\le B+\sqrt{\frac{2RBu}{k}}+\frac{2Ru}{3k}.
 \label{eq:sample}
\end{equation}

\stephead{Budget at a fixed positive tolerance}
For $\varepsilon>0$, it suffices to bound each excess term
in~\eqref{eq:sample} by $\varepsilon B/2$. Both conditions hold if
\[
 k\ge\max\left\{\frac{8Ru}{\varepsilon^2B},
                    \frac{4Ru}{3\varepsilon B}\right\}.
\]
Since $R=2m-1$, $p=m^2$, and $B$ is bounded away from zero,
a budget of $O_\varepsilon(m\log m)$ suffices. The logarithmic
factor comes from the union bound over all arc--round pairs.
Theorem~\ref{th:thin} instead takes all row shifts at $t$ selected column
offsets, adds the transposes and stages the two dimensions.
The resulting relative excess is at most $1/t$. Choosing
$t=\min\{m,\lceil1/\varepsilon\rceil\}$ suffices for every
$\varepsilon>0$, since the full family at $t=m$ is balanced.

\section{Finite-Size Certificates and Paired Timing Trials}\label{app:checks}

\subsection{Counting matched bounds}
Each instance specifies a side $m\in\{4,6,8\}$, one of the three
objectives in Table~\ref{tab:notation} and a prescribed count or
budget from $1$ through $4m^2$. This gives $3\cdot4(16+36+64)=1{,}392$
instances. For each budget objective we minimize the applicable
lower bound of Theorem~\ref{th:jointbound} over all allowed counts.
We evaluate both bounds as rational numbers and count a match
only for the same objective. A schedule can certify several budgets.
Each instance is counted once, in the first row of
Table~\ref{tab:cert} where the bounds coincide.

\begin{table}[!htbp]
\centering\small
\caption{Cumulative numbers of certified optima. The first three
numeric columns distinguish a prescribed equal count, an equal-size
budget and a variable-size budget.}
\label{tab:cert}
\renewcommand{\arraystretch}{1.15}
\begin{tabular*}{.95\linewidth}{@{\extracolsep{\fill}}lrrrr@{}}
\toprule
Upper bounds included & $\Le$ & $\La$ & $\Lv$ & Total\\
\midrule
Replayed schedules & 82 & 308 & 269 & 659\\
Staged strips (Theorem~\ref{th:thin}) & 84 & 308 & 269 & 661\\
Small budgets (Theorem~\ref{th:strip}) & 94 & 318 & 279 & 691\\
Full family (Theorem~\ref{th:zero}) & 95 & 318 & 279 & 692\\
Parallel composition & 174 & 318 & 279 & 771\\
Composition with deletion & 198 & 323 & 283 & 804\\
Disjoint root edges and composition & 204 & 323 & 283 & \textbf{810}\\
\bottomrule
\end{tabular*}
\end{table}

We replayed $714$ schedule records. Of the $558$ initial records,
$543$ concern side lengths $4$, $6$ and $8$. The other $15$ cover
larger tori. The subsequent search produced $156$ records at those
three side lengths, including $24$ based on MILP solutions, $80$ based
on feasible breadth-first search (BFS) fallbacks and $52$ obtained
by removing templates from existing schedules. These counts include
the equal-size and variable-size evaluations of a given configuration.
A feasible fallback supplies an upper bound regardless of the search
status.

Staged strips attain the prescribed-count lower bounds at
$(m,k)=(6,60)$ and $(8,112)$. Theorem~\ref{th:strip} supplies
$k=5,10,11$ on $G_6$ and $k=5,7,10,11,13,14,15$ on $G_8$,
each for all three objectives. Two copies of the balanced family
certify $256$ equal chunks on $G_8$. Composition without deletion
certifies $79$ more prescribed counts. Among the next $33$ matches,
$29$ use deletion from a single schedule and four combine schedules
before deleting templates. The latter four are $77,81,82,83$
equal chunks on $G_6$.

\subsection{Verifying the six constructions}
We number vertex $(x,y)$ by $x+my$. Let $g_6(x,y)=(1-y,1-x)$ and
$g_8(x,y)=(-y,-x)$, with coordinates reduced modulo the corresponding
side. Write $A_i$ for record $i$ in the ancillary file
\texttt{index.csv}. The two unions in Section~\ref{subsec:synthesis}
are $A_{571}$ with $g_6 A_{571}$ and $A_{605}$ with $g_8 A_{633}$.
Record $571$ has $32$ chunks on $G_6$. Records $605$ and $633$ have
$32$ and $48$ chunks on $G_8$. Their peak sums are $17$, $17$ and $25$,
respectively. Remove the last template of $g_8 A_{633}$ for the
$79$-chunk case. The balanced additions on $G_6$ and $G_8$ are
records $384$ and $389$, respectively.

\begin{table}[!htbp]
\centering\small
\caption{Equal-chunk optima obtained by separating root edges.
The vector lists the peaks before the exchange, in physical round
order. The remaining peaks after the exchange occur in reverse
order. The exchange peak is $c$.}
\label{tab:relabel}
\renewcommand{\arraystretch}{1.16}
\begin{tabular*}{.95\linewidth}{@{\extracolsep{\fill}}rrcrrr@{}}
\toprule
$m$ & $k$ & Peaks in rounds $1,\ldots,m-1$ & $c$ & $\Le(m,k)$ & $S$\\
\midrule
6 & 64 & $(4,2,4,4,2)$ & 1 & $33/64$ & 1568\\
6 & 136 & $(5,5,9,9,5)$ & 2 & $68/136$ & 1584\\
8 & 79 & $(3,4,2,4,3,2,2)$ & 1 & $41/79$ & 3742\\
8 & 80 & $(3,4,2,4,3,2,2)$ & 1 & $41/80$ & 3744\\
8 & 207 & $(4,7,7,11,10,7,5)$ & 2 & $104/207$ & 3840\\
8 & 208 & $(4,7,7,11,10,7,5)$ & 2 & $104/208$ & 3840\\
\bottomrule
\end{tabular*}
\end{table}

Inserting these six schedules in~\eqref{eq:coverdp} improves $40$
prescribed-count upper bounds and $16$ upper bounds for each budget
objective. Only the six prescribed counts in Table~\ref{tab:relabel}
give additional matches. The totals on $G_4,G_6,G_8$ are $173,282,355$.
The thresholds in Table~\ref{tab:threshold} are unchanged.

\stephead{Reproducibility}
The ancillary file \texttt{forests.csv} stores $26{,}134$ templates.
The two roots are marked by dots. At a nonroot vertex, one character
encodes $4(s-1)+d$, where $s$ is the outward step and $d=0,1,2,3$
specifies a parent in direction $+x,+y,-x,-y$, respectively.
The second word is omitted for mirrored templates.
The script \texttt{verify.py} reconstructs the transmissions, checks
source sets and arc loads, and compares the recomputed bounds with
all $1{,}392$ rows of \texttt{bounds.csv}. The three scripts
\texttt{verify.py}, \texttt{verify\_clocks.py} and
\texttt{verify\_layer\_matching.py} use only the Python standard library.

\subsection{Pairing the two timing rules}
Index a route by $2(am+b)+o$, where $(a,b)\in\mathbb Z_m^2$
is the translation and $o\in\{0,1\}$ indicates a subsequent
coordinate swap. For each $(m,t)$ and sampling mode $q$, we
initialize NumPy's PCG64 generator with seed sequence
$(20261208,m,t,q)$. Each of the $128$ trials selects $2mt$
indices uniformly from $0,\dots,2p-1$ with replacement for $q=0$
and without replacement for $q=1$. Both timing rules use the
same indices with the same multiplicities. The empirical 5th and
95th percentiles are order statistics $7$ and $122$ of the $128$
load ratios.

For each timing rule, a binary matrix records whether each template
uses an arc at an outward step or in the exchange. Multiplying by
the vector of sample multiplicities gives all corresponding arc
counts. We double the sum of the outward peaks and add the
exchange peak once. Counting occupied arc--round pairs in the
same way gives $S$. The earliest-arrival counts agree with the
recorded peak sums and message counts for all $14{,}336$ samples.
For each size we also replay the strips at $t=1,m$ and the first
trial of each random method at $t=1,m/2$ under both timings.
All $72$ replays agree with the matrix calculation. The numerical
checks use seeds $1$, $2$ and $3$ for signed integer sums and
61-bit XOR. Of the $7{,}168$ IID pairs, staging lowers, preserves
and raises the load in $6{,}846$, $146$ and $176$ cases, respectively.
The corresponding counts without replacement are $4{,}571$,
$2{,}562$ and $35$. The ancillary script \texttt{verify\_timing.py}
regenerates all paired trials and checks the data for
Fig.~\ref{fig:scale} and Table~\ref{tab:timing} using NumPy and SciPy.

\FloatBarrier
\phantomsection
\pdfbookmark[1]{References}{refsec}


\begin{thebibliography}{10}
\providecommand{\url}[1]{#1}
\csname url@samestyle\endcsname
\providecommand{\newblock}{\relax}
\providecommand{\bibinfo}[2]{#2}
\providecommand{\BIBentrySTDinterwordspacing}{\spaceskip=0pt\relax}
\providecommand{\BIBentryALTinterwordstretchfactor}{4}
\providecommand{\BIBentryALTinterwordspacing}{\spaceskip=\fontdimen2\font plus
\BIBentryALTinterwordstretchfactor\fontdimen3\font minus
  \fontdimen4\font\relax}
\providecommand{\BIBforeignlanguage}[2]{{%
\expandafter\ifx\csname l@#1\endcsname\relax
\typeout{** WARNING: IEEEtran.bst: No hyphenation pattern has been}%
\typeout{** loaded for the language `#1'. Using the pattern for}%
\typeout{** the default language instead.}%
\else
\language=\csname l@#1\endcsname
\fi
#2}}
\providecommand{\BIBdecl}{\relax}
\BIBdecl

\bibitem{adiga2005bluegenel}
N.~R. Adiga, M.~A. Blumrich, D.~Chen, P.~Coteus, A.~Gara, M.~E. Giampapa,
  P.~Heidelberger, S.~Singh, B.~D. Steinmacher-Burow, T.~Takken, M.~Tsao, and
  P.~Vranas, ``{Blue Gene/L} torus interconnection network,'' \emph{IBM J. Res.
  Dev.}, vol.~49, no. 2/3, pp. 265--276, 2005.

\bibitem{chen2011bluegeneq}
D.~Chen, N.~A. Eisley, P.~Heidelberger, R.~M. Senger, Y.~Sugawara, S.~Kumar,
  V.~Salapura, D.~L. Satterfield, B.~Steinmacher-Burow, and J.~J. Parker, ``The
  {IBM Blue Gene/Q} interconnection network and message unit,'' in \emph{Proc.
  ACM/IEEE SC}, 2011, pp. 1--10, art. no. 26.

\bibitem{kumar2014bluegeneqcollectives}
S.~Kumar, A.~Mamidala, P.~Heidelberger, D.~Chen, and D.~Faraj, ``Optimization
  of {MPI} collective operations on the {IBM Blue Gene/Q} supercomputer,''
  \emph{Int. J. High Perform. Comput. Appl.}, vol.~28, no.~4, pp. 450--464,
  2014.

\bibitem{ajima2018tofud}
Y.~Ajima, T.~Kawashima, T.~Okamoto, N.~Shida, K.~Hirai, T.~Shimizu,
  S.~Hiramoto, Y.~Ikeda, T.~Yoshikawa, K.~Uchida, and T.~Inoue, ``The {Tofu
  Interconnect D},'' in \emph{Proc. IEEE Int. Conf. Cluster Computing
  (CLUSTER)}, 2018, pp. 646--654.

\bibitem{sato2022fugaku}
M.~Sato, Y.~Kodama, M.~Tsuji, and T.~Odajima, ``Co-design and system for the
  supercomputer {Fugaku},'' \emph{IEEE Micro}, vol.~42, no.~2, pp. 26--34,
  2022.

\bibitem{jouppi2023tpuv4}
N.~Jouppi, G.~Kurian, S.~Li, P.~Ma, R.~Nagarajan, L.~Nai, N.~Patil,
  S.~Subramanian, A.~Swing, B.~Towles, C.~Young, X.~Zhou, Z.~Zhou, and D.~A.
  Patterson, ``{TPU v4}: An optically reconfigurable supercomputer for machine
  learning with hardware support for embeddings,'' in \emph{Proc. 50th Annu.
  Int. Symp. Computer Architecture (ISCA)}, 2023, pp. 1--14, art. no. 82.

\bibitem{vahdat2023tpuv5p}
\BIBentryALTinterwordspacing
A.~Vahdat and M.~Lohmeyer, ``Enabling next-generation {AI} workloads:
  Announcing {TPU v5p} and {AI Hypercomputer},'' Google Cloud Blog, Dec. 2023.
  [Online]. Available:
  \url{https://cloud.google.com/blog/products/ai-machine-learning/introducing-cloud-tpu-v5p-and-ai-hypercomputer}
\BIBentrySTDinterwordspacing

\bibitem{lie2023cerebras}
S.~Lie, ``{Cerebras} architecture deep dive: First look inside the
  hardware/software co-design for deep learning,'' \emph{IEEE Micro}, vol.~43,
  no.~3, pp. 18--30, 2023.

\bibitem{sp}
\BIBentryALTinterwordspacing
M.~Cherniavskii, A.~Kupavskii, G.~Mironov, and S.~Moiseev, ``{SP-Allreduce}:
  Symmetric tree schedules for tori and beyond,'' arXiv:2610.16387v1, 2026.
  [Online]. Available: \url{https://arxiv.org/abs/2610.16387v1}
\BIBentrySTDinterwordspacing

\bibitem{rabenseifner2004reduction}
R.~Rabenseifner, ``Optimization of collective reduction operations,'' in
  \emph{Proc. Int. Conf. Comput. Sci. (ICCS)}, 2004, pp. 1--9.

\bibitem{thakur2005mpich}
R.~Thakur, R.~Rabenseifner, and W.~Gropp, ``Optimization of collective
  communication operations in {MPICH},'' \emph{Int. J. High Perform. Comput.
  Appl.}, vol.~19, no.~1, pp. 49--66, 2005.

\bibitem{chan2007collective}
E.~Chan, M.~Heimlich, A.~Purkayastha, and R.~van~de Geijn, ``Collective
  communication: Theory, practice, and experience,'' \emph{Concurrency Comput.:
  Pract. Exp.}, vol.~19, no.~13, pp. 1749--1783, 2007.

\bibitem{patarasuk2009ring}
P.~Patarasuk and X.~Yuan, ``Bandwidth optimal all-reduce algorithms for
  clusters of workstations,'' \emph{J. Parallel Distrib. Comput.}, vol.~69,
  no.~2, pp. 117--124, 2009.

\bibitem{chan2006multiport}
E.~Chan, R.~van~de Geijn, W.~Gropp, and R.~Thakur, ``Collective communication
  on architectures that support simultaneous communication over multiple
  links,'' in \emph{Proc. ACM PPoPP}, 2006, pp. 2--11.

\bibitem{jain2010bucket}
N.~Jain and Y.~Sabharwal, ``Optimal bucket algorithms for large {MPI}
  collectives on torus interconnects,'' in \emph{Proc. ACM Int. Conf.
  Supercomput. (ICS)}, 2010, pp. 27--36.

\bibitem{sack2012nonminimal}
P.~Sack and W.~Gropp, ``Faster topology-aware collective algorithms through
  non-minimal communication,'' in \emph{Proc. ACM PPoPP}, 2012, pp. 45--54.

\bibitem{sack2015multiported}
------, ``Collective algorithms for multiported torus networks,'' \emph{ACM
  Trans. Parallel Comput.}, vol.~1, no.~2, 2015, art. no. 12.

\bibitem{kumar2013bluegene}
S.~Kumar and D.~Faraj, ``Optimization of {MPI\_Allreduce} on the {Blue Gene/Q}
  supercomputer,'' in \emph{Proc. ACM EuroMPI}, 2013, pp. 97--103.

\bibitem{desensi2025bine}
D.~De~Sensi, S.~Pasqualoni, L.~Piarulli, T.~Bonato, S.~Ba, M.~Turisini,
  J.~Domke, and T.~Hoefler, ``Bine trees: Enhancing collective operations by
  optimizing communication locality,'' in \emph{Proc. ACM/IEEE SC}, 2025, pp.
  1901--1916.

\bibitem{desensi2024swing}
D.~De~Sensi, T.~Bonato, D.~Saam, and T.~Hoefler, ``{Swing}: Short-cutting rings
  for higher bandwidth allreduce,'' in \emph{Proc. USENIX NSDI}, 2024, pp.
  1445--1462.

\bibitem{trivance}
A.~J{\"u}r{\ss}, V.~Addanki, and S.~Schmid, ``{Trivance}: Latency-optimal
  {AllReduce} by shortcutting multiport networks,'' in \emph{Proc. ACM
  SIGCOMM}, 2026, pp. 160--176.

\bibitem{sccl}
Z.~Cai, Z.~Liu, S.~Maleki, M.~Musuvathi, T.~Mytkowicz, J.~Nelson, and
  O.~Saarikivi, ``Synthesizing optimal collective algorithms,'' in \emph{Proc.
  ACM PPoPP}, 2021, pp. 62--75.

\bibitem{optccl}
R.~Shapley, R.~Agarwal, and D.~Shmoys, ``{OptCCL}: Scalable synthesis of
  optimal collective communication algorithms,'' in \emph{Proc. ACM SIGCOMM},
  2026, pp. 177--189.

\bibitem{shah2023taccl}
A.~Shah, V.~Chidambaram, M.~Cowan, S.~Maleki, M.~Musuvathi, T.~Mytkowicz,
  J.~Nelson, O.~Saarikivi, and R.~Singh, ``{TACCL}: Guiding collective
  algorithm synthesis using communication sketches,'' in \emph{Proc. USENIX
  NSDI}, 2023, pp. 593--612.

\bibitem{liu2024teccl}
X.~Liu, B.~Arzani, S.~K.~R. Kakarla, L.~Zhao, V.~Liu, M.~Castro, S.~Kandula,
  and L.~Marshall, ``Rethinking machine learning collective communication as a
  multi-commodity flow problem,'' in \emph{Proc. ACM SIGCOMM}, 2024, pp.
  16--37.

\bibitem{syccl}
J.~Cao, S.~Shi, J.~Gao, W.~Liu, Y.~Yang, Y.~Xu, Z.~Zheng, Y.~Guan, K.~Qian,
  Y.~Liu, M.~Xu, T.~Wang, N.~Wang, J.~Dong, B.~Fu, D.~Cai, and E.~Zhai,
  ``{SyCCL}: Exploiting symmetry for efficient collective communication
  scheduling,'' in \emph{Proc. ACM SIGCOMM}, 2025, pp. 645--662.

\bibitem{hete}
C.~Hei, F.~Li, J.~Li, J.~Cao, C.~Gao, X.~Sha, T.~Liu, D.~Zhang, E.~Zhai, and
  X.~Wang, ``{HeteCCL}: Synthesizing near-optimal collective communication
  schedules for heterogeneous {GPU} clusters,'' in \emph{Proc. USENIX NSDI},
  2026, pp. 2533--2551.

\bibitem{blink}
G.~Wang, S.~Venkataraman, A.~Phanishayee, J.~Thelin, N.~Devanur, and I.~Stoica,
  ``{Blink}: Fast and generic collectives for distributed {ML},'' in
  \emph{Proc. Machine Learning and Systems (MLSys)}, vol.~2, 2020, pp. 172--186.

\bibitem{forest}
L.~Zhao, S.~Maleki, Y.~Wang, Z.~Wang, Z.~Yang, H.~Pourreza, and
  A.~Krishnamurthy, ``{ForestColl}: Throughput-optimal collective
  communications on heterogeneous network fabrics,'' in \emph{Proc. USENIX
  NSDI}, 2026, pp. 2067--2093.

\bibitem{cowan2023mscclang}
M.~Cowan, S.~Maleki, M.~Musuvathi, O.~Saarikivi, and Y.~Xiong, ``{MSCCLang}:
  Microsoft collective communication language,'' in \emph{Proc. ACM ASPLOS},
  vol.~2, 2023, pp. 502--514.

\bibitem{hwang2026mscclpp}
C.~Hwang, P.~Cheng, R.~Dathathri, A.~Jangda, S.~Maleki, M.~Musuvathi,
  O.~Saarikivi, A.~Shah, Z.~Yang, B.~Li, C.~Rocha, Q.~Zhou, M.~Ghazimirsaeed,
  S.~Anantharamu, and J.~Jose, ``{MSCCL++}: Rethinking {GPU} communication
  abstractions for {AI} inference,'' in \emph{Proc. ACM ASPLOS}, vol.~2, 2026, pp. 1201--1215.

\bibitem{luczynski2024wafer}
P.~Luczynski, L.~Gianinazzi, P.~Iff, L.~Wilson, D.~De~Sensi, and T.~Hoefler,
  ``Near-optimal wafer-scale reduce,'' in \emph{Proc. ACM HPDC}, 2024, pp.
  334--347.

\bibitem{mclaren2018pincer}
\BIBentryALTinterwordspacing
I.~M. McLaren, N.~P. Jouppi, C.~H. Chao, G.~M. Thorson, and B.~H. Roune,
  ``Parallel processing of reduction and broadcast operations on large datasets
  of non-scalar data,'' U.S. Patent 10 055 692 B1, Aug. 2018. [Online].
  Available: \url{https://patents.google.com/patent/US10055692B1/en}
\BIBentrySTDinterwordspacing

\bibitem{hoefler2022hamming}
T.~Hoefler, T.~Bonato, D.~{De Sensi}, S.~{Di Girolamo}, S.~Li, M.~Heddes,
  J.~Belk, D.~Goel, M.~Castro, and S.~Scott, ``{HammingMesh}: A network
  topology for large-scale deep learning,'' in \emph{Proc. Int. Conf. High
  Performance Computing, Networking, Storage and Analysis (SC)}, 2022, pp. 1--18, art. no. 11.

\bibitem{zhao2025direct}
\BIBentryALTinterwordspacing
L.~Zhao, S.~Pal, T.~Chugh, W.~Wang, J.~Fantl, P.~Basu, J.~Khoury, and
  A.~Krishnamurthy, ``Efficient {Direct-Connect} topologies for collective
  communications,'' in \emph{Proc. 22nd USENIX Symposium on Networked Systems
  Design and Implementation (NSDI)}, 2025, pp. 705--737. [Online]. Available:
  \url{https://www.usenix.org/conference/nsdi25/presentation/zhao-liangyu}
\BIBentrySTDinterwordspacing

\bibitem{hu2025demystifying}
\BIBentryALTinterwordspacing
Z.~Hu, S.~Shen, T.~Bonato, S.~Jeaugey, C.~Alexander, E.~Spada, J.~Dinan,
  J.~R. Hammond, and T.~Hoefler, ``Demystifying {NCCL}: An in-depth analysis of
  {GPU} communication protocols and algorithms,'' in \emph{Proc. IEEE
  Symp. High-Performance Interconnects (HOTI)}, 2025, pp. 48--59,
  doi: \href{https://doi.org/10.1109/HOTI66940.2025.00024}{10.1109/HOTI66940.2025.00024}.
\BIBentrySTDinterwordspacing

\bibitem{williams2025nccl}
\BIBentryALTinterwordspacing
B.~Williams, M.~Mubarak, K.~Caton, and M.~Nicely, ``Understanding {NCCL} tuning
  to accelerate {GPU}-to-{GPU} communication,'' NVIDIA Technical Blog, Jul.
  2025. [Online]. Available:
  \url{https://developer.nvidia.com/blog/understanding-nccl-tuning-to-accelerate-gpu-to-gpu-communication/}
\BIBentrySTDinterwordspacing

\end{thebibliography}
\end{document}